\documentclass[twocolumn]{aastex701}

\usepackage{graphicx}
\usepackage{amsmath}
\usepackage{amssymb}
\usepackage{caption}
\usepackage[usenames,dvipsnames]{xcolor}

\usepackage{amstext}
\usepackage{mathtools}
\usepackage{siunitx}
\usepackage{physics}
\usepackage{xspace}
\usepackage{cleveref}
\usepackage{multirow}
\usepackage{subcaption}
\usepackage{newtxtext,newtxmath}

\DeclareSIUnit{\parsec}{pc}
\DeclareSIUnit{\pc}{pc}
\DeclareSIUnit{\year}{yr}
\newcommand{\Msun}{\ensuremath{\mathrm{M}_{\odot}}\xspace}

\newcommand{\omegacen}{\(\omega\)\thinspace{Cen}\xspace}

\newcommand{\HST}{\textit{HST}\xspace}

\newcommand{\octofitter}{\textsc{Octofitter}\xspace}

\usepackage[normalem]{ulem}
\usepackage{soul}
\setul{1ex}{1.2pt}
\setstcolor{red}

\usepackage{booktabs}

\defcitealias{Anderson2010}{AvdM10}
\defcitealias{Haberle2024}{H24}

\begin{document}

\title{The mass and position of the intermediate-mass black hole in \(\omega\)\thinspace{Centauri} from orbit modeling of fast-moving stars}

\shorttitle{The mass and position of the IMBH in \(\omega\)\thinspace{Cen} from orbit modeling of fast-moving stars}

\shortauthors{H\'{e}nault-Brunet, Hayduk \& Thompson}

\author[gname=Vincent, sname=H\'{e}nault-Brunet, orcid=0000-0003-2927-5465]{Vincent H\'{e}nault-Brunet}
\affiliation{Department of Astronomy and Physics, Saint Mary's University,
    923 Robie Street, Halifax, B3H 3C3, Canada}
\email[show]{vincent.henault@smu.ca}

\author[gname=Mackenzie, sname=Hayduk, orcid=0009-0007-6433-5327]{Mackenzie Hayduk}
\affiliation{Department of Astronomy and Physics, Saint Mary's University,
    923 Robie Street, Halifax, B3H 3C3, Canada}
\email[show]{mackenzie.hayduk@smu.ca}

\author[gname=William, sname=Thompson, orcid=0000-0001-5684-4593]{William Thompson}
\affiliation{NRC Herzberg Astronomy and Astrophysics, 5071 West Saanich Road, Victoria, BC, V9E 2E7, Canada}
\email{}

\begin{abstract}

Intermediate-mass black holes (IMBHs), with masses $\sim\!10^2$--$10^5$ \Msun,
may represent a missing link between stellar-mass and supermassive black
holes, yet few compelling candidates are known. In the Milky Way globular
cluster \omegacen, H{\"a}berle et al. (2024) recently identified several stars
near the cluster center with projected velocities exceeding the escape
velocity of the cluster alone, implying the presence of a central compact
object with a mass
$M_\bullet\gtrsim8\times10^3$ \Msun and making it a strong IMBH candidate.
We follow up on this work by simultaneously fitting bound Keplerian orbits
around an IMBH to the five most reliably measured fast-moving stars, using
their sky positions, proper motions, accelerations, and, for two stars,
line-of-sight velocities, while marginalizing over the unmeasured
line-of-sight distances and velocities. Assuming these stars are among the fastest
members of a population orbiting the IMBH, we infer an IMBH mass of
$M_\bullet = 4.5^{+1.2}_{-0.7}\times10^4$~\Msun\ and localize it on the
sky to within about $0.5''$ ($68\%$ credibility). We find a lower limit of
$M_\bullet > 3.2\times10^4$~\Msun\ at $99\%$ credibility, which changes by at
most 4\% across the priors we tested and remains at $2.8\times10^4$~\Msun\ or above when any single star
is excluded.
The measured accelerations are not yet significant, but our fits indicate that the fastest
stars will likely show detectable accelerations within the next decade. The
framework presented here yields orbital solutions with
testable predictions for confirming the IMBH and determining its properties
with greater precision in the near future.

\end{abstract}


\section{Introduction}
\label{sec:intro}

Black holes have been identified across a wide range of masses, from a few solar masses
(stellar-mass black holes that are end products of massive star evolution) to
tens of billions of solar masses, but intermediate-mass black holes (IMBHs), between
$\sim10^2$ and $10^5$ \Msun, remain elusive. IMBHs are potential seeds for the growth of supermassive black holes (SMBHs)
in the early universe \citep{Greene2020, Inayoshi2020}, and are expected to
produce intermediate mass ratio inspirals detectable by LISA
\citep[see e.g.][]{ArcaSedda2021}.
Yet,
observational evidence for IMBHs in the local universe, and in globular clusters (GCs) in
particular, is scarce and heavily debated. In more distant systems, black holes
with masses $\gtrsim100$~\Msun have been found from gravitational
wave detections \citep[e.g. GW231123, a binary with components of $\sim137$ and
$\sim103$\,\Msun;][]{GW231123}. At the other extreme of the IMBH mass range,
dynamical and accretion signatures suggest that a high fraction of
$10^9$--$10^{10}$~\Msun galaxies host black holes with a mass $\sim10^5$~\Msun
\citep[see][and references therein]{Greene2020}. For now, however, a clear gap
persists between these two extremes in our understanding of black hole demographics.

Omega Centauri (\omegacen) is the most massive GC in the
Milky Way and is commonly interpreted as the stripped nucleus of an accreted and
tidally disrupted dwarf galaxy \citep[e.g.][]{Bekki2003, Hilker2000}. %
Its large mass ($\sim4\times10^6 \, \Msun$; e.g. \citealt{Baumgardt2023},
\citealt{Dickson2023}), complex stellar populations with a significant
metallicity spread \citep[e.g.][]{Freeman1975, Bedin2004, Villanova2014}, and
Galactic kinematics linking it to the
\textit{Gaia}-Sausage/Enceladus accretion event \citep{Massari2019, Callingham2022} all
point to a dwarf galaxy progenitor. These properties, together with its
proximity \citep[5.43\,kpc;][]{BaumgardtVasiliev2021}, make \omegacen a
promising and extensively studied candidate IMBH host. As a likely stripped
nucleus, it offers a rare window into the central black hole population of
dwarf galaxies, informing our understanding of the black hole-galaxy mass relation
and SMBH seeding scenarios \citep[e.g.][]{Volonteri_2010, Greene_2012,
GonzalezPrieto2025, Torniamenti2026}.

Several previous studies have argued for the presence of an IMBH in \omegacen
\citep[e.g.][]{Noyola2008, Noyola2010, Jalali2012, Baumgardt2017}, %
but these have been contested. The observational signatures of an IMBH are
often degenerate with those of a central population of stellar-mass black holes,
with velocity anisotropy, and even with the uncertainty in the position of
the cluster center
\citep[e.g.][]{vdM2010, Zocchi2017, Zocchi2019, Baumgardt2019, Dickson2024}.

Recently, \citet[][hereafter \citetalias{Haberle2024}]{Haberle2024} presented
new evidence for an IMBH in \omegacen by identifying several fast-moving stars
in the central $3''$ (0.08 pc) of the cluster that exceed its central escape
velocity in the absence of an IMBH ($v_\mathrm{esc} = 62$~km\,s$^{-1}$).
From an initial sample of seven such stars, they retained five
(hereafter stars A, C, D, E, F) whose velocities are at least $3\sigma$ above
the escape velocity; stars B and G fall below this threshold, they are
partially blended with neighboring stars and have comparatively poor point-spread function fits, which
inflates their astrometric errors.

\citetalias{Haberle2024}
argued that the only reasonable explanation for the fast stars is that they
are bound to an IMBH\footnote{Note however that deep radio observations have found no
evidence of accretion onto the IMBH, implying a very low accretion efficiency
or a low gas density around it \citep{Mahida2026}.}. The discovery
rests on a high-precision proper-motion subsample of the innermost stars in
\omegacen, drawn from a catalog of \HST observations spanning more than 20
years \citep{OMEGACat_pm}. \citetalias{Haberle2024} applied quality cuts to
the linear proper-motion fit of each position time series (including a
reduced $\chi^2 < 10$ in each coordinate), and confirmed color-magnitude
diagram (CMD) membership. They argued
against the three obvious alternatives to a central massive object to explain the fast stars: Milky Way
contamination, which is unlikely so close to the cluster center; binarity with
a stellar-mass black hole companion, which would require orbital periods short
enough ($\lesssim10$~yr) to produce curvature that the 21-year baseline does
not show; and dynamical ejections, which would imply an ejection rate high
enough to deplete \omegacen in $\sim2.5$~Gyr.

Analyzing the 2D velocities of the remaining five robustly measured
fast-moving stars and assuming that a central object keeps them bound
to the cluster, \citetalias{Haberle2024} inferred a lower limit of
$M_\bullet\gtrsim8{,}200$~\Msun on the IMBH mass. They also jointly fitted the
(marginal and largely non-significant) acceleration measurements along with
escape velocity constraints from the same 2D velocities, setting the black
hole's mass, position, and the line-of-sight (LOS) distance between the black
hole and each of the five fast-moving stars as free parameters. This yielded a
99\% confidence lower limit of $M_\bullet\gtrsim21{,}000$~\Msun, with an
unconstrained upper limit. Their IMBH position estimate, $\approx0.77''$ northeast of the \HST
star-count center of \citet[hereafter \citetalias{Anderson2010}]{Anderson2010},
rests mainly on the marginal $2\sigma$ acceleration signal of star D and is
consistent with that center within uncertainties.

\citetalias{Haberle2024} also compared their observations with existing
$N$-body simulations of clusters with different IMBH masses
\citep{Baumgardt2019}. The 2D velocity distribution \citep[see
also][]{OMEGACat_kin} and the fraction of fast-moving stars in the inner
$10''$ are best matched by models with IMBH masses of
$39{,}000$--$47{,}000\,\Msun$. Models below $\sim20{,}000\,\Msun$ predict no
fast-moving stars at all, and those above $\sim78{,}000\,\Msun$ overpredict
their fraction.

In this work, we follow up on the analysis of \citetalias{Haberle2024}, which
did not model individual stellar orbits or exploit the directional
information of the proper motion vectors. We model all five stars as being
on bound Keplerian orbits around a single IMBH and fit for its mass and sky
position, requiring the stars' positions, proper motion vectors,
accelerations, and LOS velocities (when available) to be jointly consistent.
Using the full proper motion vector rather than its
magnitude restricts which combinations of mass, orbital shape, and
orientation are self-consistent for each star, and requiring all five to
share a common center constrains the IMBH position as well. This is the
established route to precise central-mass measurements at the Galactic center
\citep[e.g.][]{Ghez2008, Gillessen2017}, which we apply here to a candidate
IMBH, although with a much smaller fraction of each orbit covered by the
observations.

Since the sky position and proper motion of each star are measured, the only
unknowns of its orbit are its LOS distance and velocity, or its LOS distance
alone for the two stars with measured LOS velocities. We marginalize over these
unknowns for every star and evaluate the posterior of the IMBH mass and sky
position directly on a grid. We find a lower limit of
$M_\bullet > 3.2\times10^4\,\Msun$ at $99\%$ credibility. We infer
$M_\bullet = 4.5^{+1.2}_{-0.7}\times10^4\,\Msun$, consistent with the
$N$-body models favored by \citetalias{Haberle2024}.

This paper is structured as follows.
Section \ref{sec:model} describes the orbital model, the likelihood and
priors, and how we compute the posterior. Section \ref{sec:results}
presents the resulting constraints on the IMBH mass and position, together
with the orbits of the stars, their predicted LOS velocities, and tests on mock
data. In Section \ref{sec:discussion}, we discuss these
constraints and forecast when the accelerations of the stars will become
detectable. We conclude in Section
\ref{sec:conclusions}.

\section{Orbit model and posterior} \label{sec:model}

\subsection{Orbital model}
\label{sec:orbit_model}

We treat each of the five most reliably measured fast-moving stars
identified by \citetalias{Haberle2024} (A, C, D, E, F) as a test particle on
a bound Keplerian orbit around the same IMBH. We neglect the pull of all other
stars, both of the five on one another and of the much more numerous slower
stars around them. Individually, each star is lighter than the IMBH by a
factor $M_\star/M_\bullet \lesssim 10^{-4}$. Even for the closest pair of
fast stars (C and D, separated by $0.50''$), the star--star acceleration is
at most $\sim\!10^{-4}$ of the acceleration due to the IMBH, and another star
would perturb an orbit appreciably only if it passed much closer to it than
this. Collectively, the mass in stars and stellar remnants enclosed by the
orbits is small compared with the IMBH mass, because the stars lie well within the sphere of influence of
the IMBH. Even at our $99\%$ lower
limit on the mass, $M_\bullet = 3.2\times10^4\,\Msun$
(Section~\ref{sec:mass_position}), and for a central velocity dispersion
$\sigma_0 \approx 20\,\mathrm{km\,s^{-1}}$ \citep{Anderson2010,
Pechetti2024, Watkins2015}, the sphere of influence $r_\mathrm{inf} =
GM_\bullet/\sigma_0^2 \approx 0.35\,\mathrm{pc}$ is at least five times larger
than both the projected separations of the stars from the inferred IMBH
position ($0.012$--$0.058\,\mathrm{pc}$) and their median 3D distances from it
($0.023$--$0.069\,\mathrm{pc}$; Section~\ref{sec:orbits}).

At a reference epoch $t_0$, the orbit of each star is fully determined by the IMBH mass $M_\bullet$ and the 3D position and velocity of
the star relative to the IMBH. The sky components of both follow from the
data and the parameters shared by all stars: the projected offset of the star
from the IMBH follows from its observed position once the IMBH position is
specified, and its plane-of-sky velocity from its proper motion and the parallax
$\varpi$. The only unknowns of each orbit are
therefore the LOS offset $z$ of the star from the IMBH and its LOS velocity
$v_z$, which is measured for stars E and F. The parameters shared by all
stars are $M_\bullet$, $\varpi$, and the offsets $(\Delta\alpha^*_0,\,
\Delta\delta_0)$ of the IMBH in right ascension (RA; $\alpha$) and
declination (Dec; $\delta$) from the adopted reference position
(Section~\ref{sec:likelihood}). Throughout, an asterisk denotes a quantity in
RA already multiplied by $\cos\delta$, so that $\Delta\alpha^*$, like
$\Delta\delta$, is an angular offset on the sky. The orbital elements (period $P$, semi-major axis $a$,
eccentricity $e$, inclination $i$ measured from the plane of the sky,
argument of pericenter $\omega$, longitude of the ascending node $\Omega$,
and the time of pericenter passage) follow from the position,
velocity, and $M_\bullet$. We use them to express the priors
(Section~\ref{sec:model_priors}) and to describe the inferred orbits
(Section~\ref{sec:orbits}).

\subsection{Data and likelihood}
\label{sec:likelihood}

\begin{figure*}[!tbp]
    \centering
    \includegraphics[width=\textwidth]{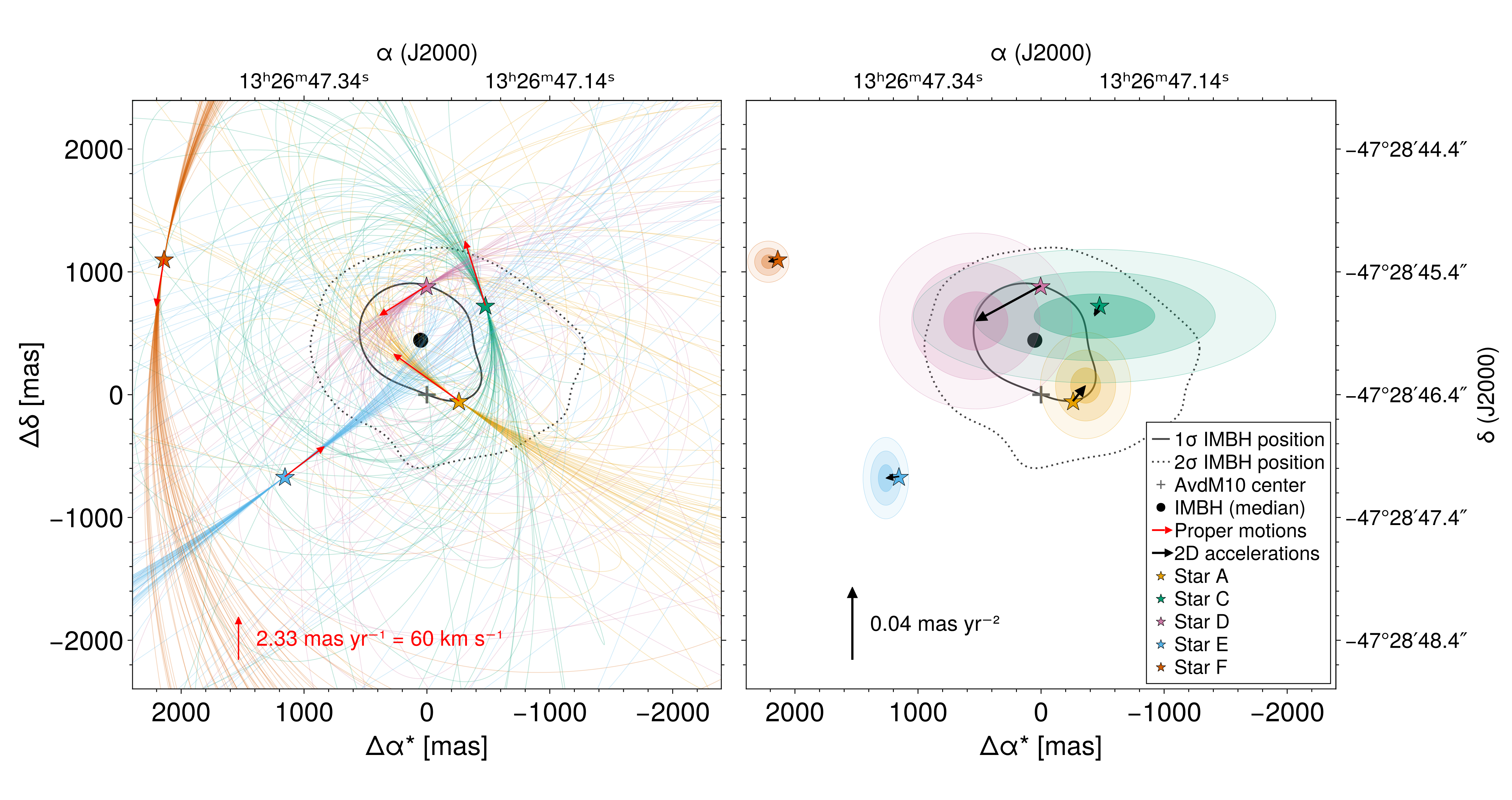}
    \caption{Proper motions and accelerations of the fast-moving stars in
    \omegacen.
    Colored stars mark the measured sky positions of the five stars.
    \textit{Left:} Measured proper motion vector for each star (red arrows).
    \textit{Right:} Measured 2D acceleration vector for each star (black
    arrows), with filled ellipses indicating the $1\sigma$, $2\sigma$, and
    $3\sigma$ uncertainty regions at the vector tips. Reference scale vectors
    are shown in the lower-left corner of each panel. Axes show offset
    coordinates in mas relative to the \citetalias{Anderson2010} center, which
    is marked by the gray plus sign at the origin, with absolute
    equatorial coordinates (J2000) on the top and right axes.
    Overlaid in both panels is the 2D posterior distribution of the IMBH
    position on the sky for the baseline fit (Section~\ref{sec:mass_position}).
    Solid and dotted contours enclose the $1\sigma$ and $2\sigma$ ($68\%$ and
    $95\%$) credible regions (KDE-smoothed), and the filled black circle marks
    the median IMBH position. The faint colored curves in the left panel show 50 orbits per
    star, drawn from the posterior draws (Section~\ref{sec:grid}),
    illustrating the range of sky-plane trajectories consistent with the
    data.}
    \label{fig:imbh_position}
\end{figure*}

All measurements are taken from \citetalias{Haberle2024} and summarized in
Table~\ref{tab:stardata}. The positions, proper motions, and accelerations
refer to $t_0 = 2012.0$, the reference epoch of the oMEGACat astrometric
catalog \citep{OMEGACat_pm}, and were derived from \HST astrometry spanning
2002--2023. The LOS velocities of stars E and F
come from VLT/MUSE spectroscopy \citep{Nitschai2023}, obtained
between 2014 and 2022 and averaged over multiple epochs, so that no single
spectroscopic epoch is defined. We nonetheless compare them with the model
LOS velocities at $t_0$, the epoch of the astrometry, since for the inferred
orbits the LOS velocity of either star changes by much less than its
measurement uncertainty between 2012 and 2022.
Figure~\ref{fig:imbh_position} shows the sky positions of
the five stars relative to the \citetalias{Anderson2010} center, together with
their measured proper-motion and acceleration vectors. Uncertainty regions are
shown only for the accelerations (those of the proper motions are too small to
be visible at this scale). None of the accelerations differs significantly from
zero.

\paragraph{Position likelihood.}
The position of the IMBH on the sky may not coincide exactly with any
of the photometric or kinematic cluster center estimates published
\citep[e.g.][]{Anderson2010, Goldsbury2010, Haberle2024}. We therefore treat
its offsets $\Delta\alpha^*_0$ and $\Delta\delta_0$ from a reference position
as free parameters. As the reference position we adopt the star-count center of
\citetalias{Anderson2010}, at $\alpha = 13^{\rm h}26^{\rm m}47\fs24$,
$\delta = -47\arcdeg28\arcmin46\farcs45$.
The sky position of each star $i$ at the reference epoch then
contributes a Gaussian log-likelihood term\footnote{Throughout, $\mathcal{N}(\mathbf{x}
\mid \boldsymbol{\mu},\, \boldsymbol{\Sigma})$ denotes the multivariate normal
distribution with mean $\boldsymbol{\mu}$ and covariance $\boldsymbol{\Sigma}$,
evaluated at $\mathbf{x}$.}
\begin{equation}
  \ln \mathcal{L}_{\mathrm{pos},i} =
  \ln \mathcal{N}\!\left(
    \begin{bmatrix}\Delta\alpha^*_{i,\mathrm{obs}} \\ \Delta\delta_{i,\mathrm{obs}}
    \end{bmatrix}
    \;\Bigg|\;
    \begin{bmatrix}\Delta\alpha^*_0 + \Delta\alpha^*_{i,\mathrm{model}} \\
                   \Delta\delta_0  + \Delta\delta_{i,\mathrm{model}}
    \end{bmatrix},\,
    \sigma_\mathrm{pos}^2\,\mathbf{I}
  \right),
  \label{eq:lnl_pos}
\end{equation}
where $(\Delta\alpha^*_{i,\mathrm{obs}},\,\Delta\delta_{i,\mathrm{obs}})$ are
the observed projected separations of star $i$ from the
\citetalias{Anderson2010} center,
$(\Delta\alpha^*_{i,\mathrm{model}},\,\Delta\delta_{i,\mathrm{model}})$ are
the projected separations of star $i$ from the IMBH predicted by its orbit at
the reference epoch, and $\sigma_\mathrm{pos} = 0.5\,\mathrm{mas}$ is our
adopted positional uncertainty, consistent with the astrometric precision of
\HST measurements and with the significant figures reported for the positions
in \citetalias{Haberle2024}. The same value is adopted for all five stars and
for both coordinates, with $\mathbf{I}$ the $2\times2$ identity matrix, so
that the positional uncertainties are taken to be isotropic and uncorrelated.

\paragraph{Proper-motion likelihood.}
For each star we define a likelihood term for the observed proper-motion components
$(\mu_{\alpha^*},\, \mu_\delta)$. For a given orbit, the model predicts
$\mu_{\alpha^*}^\mathrm{model}$ and $\mu_{\delta}^\mathrm{model}$ from the
orbital velocity at $t_0$ projected on the sky, converted to angular units using the parallax $\varpi$. The
log-likelihood contribution is, for star $i$,
\begin{equation}
  \ln \mathcal{L}_{\mathrm{PM},i} =
  \ln \mathcal{N}\!\left(
    \begin{bmatrix}\mu_{\alpha^*,i} \\ \mu_{\delta,i} \end{bmatrix}
    \;\Bigg|\;
    \begin{bmatrix}\mu_{\alpha^*,i}^\mathrm{model} \\ \mu_{\delta,i}^\mathrm{model}\end{bmatrix},\,
    \boldsymbol{\Sigma}_{\mu,i}
  \right),
  \label{eq:lnl_pm}
\end{equation}
where the $2\times2$ covariance matrix is built from the measurement
uncertainties $(\sigma_{\mu_{\alpha^*},i},\, \sigma_{\mu_\delta,i})$ as
\begin{equation}
  \boldsymbol{\Sigma}_{\mu,i} =
  \begin{bmatrix}
    \sigma_{\mu_{\alpha^*},i}^2 &
      \rho_i\,\sigma_{\mu_{\alpha^*},i}\,\sigma_{\mu_\delta,i} \\[2pt]
    \rho_i\,\sigma_{\mu_{\alpha^*},i}\,\sigma_{\mu_\delta,i} &
      \sigma_{\mu_\delta,i}^2
  \end{bmatrix},
  \label{eq:cov_pm}
\end{equation}
with $\rho_i$ the correlation between the two components. Since
\citetalias{Haberle2024} do not report correlations, we set
$\rho_i = 0$ and $\boldsymbol{\Sigma}_{\mu,i}$ is diagonal for the fits
presented here.
The proper-motion
data used here are measured in the rest frame of the cluster (i.e.\ after subtraction
of the mean cluster motion), so no systemic offset term is required.

\paragraph{Acceleration likelihood.}
Analogously, the observed proper-motion acceleration components
$(\dot\mu_{\alpha^*},\, \dot\mu_\delta)$ at $t_0$ contribute, for star $i$:
\begin{equation}
  \ln \mathcal{L}_{\mathrm{acc},i} =
  \ln \mathcal{N}\!\left(
    \begin{bmatrix}\dot\mu_{\alpha^*,i} \\ \dot\mu_{\delta,i} \end{bmatrix}
    \;\Bigg|\;
    \begin{bmatrix}\dot\mu_{\alpha^*,i}^\mathrm{model} \\ \dot\mu_{\delta,i}^\mathrm{model}\end{bmatrix},\,
    \boldsymbol{\Sigma}_{\dot\mu,i}
  \right).
  \label{eq:lnl_acc}
\end{equation}
Here $\boldsymbol{\Sigma}_{\dot\mu,i}$ is constructed from the acceleration
uncertainties $(\sigma_{\dot\mu_{\alpha^*},i}, \sigma_{\dot\mu_\delta,i})$ in
the same way as $\boldsymbol{\Sigma}_{\mu,i}$ above, and is likewise diagonal
for the fits presented here.
We include this term unless stated otherwise, and compare the results with
and without it in Section~\ref{sec:priors}.

\paragraph{Line-of-sight velocity.}
For stars E and F, indexed by $j$, we include a Gaussian LOS velocity
likelihood,
\begin{equation}
\begin{split}
  \ln \mathcal{L}_{v_\mathrm{LOS},j} = \ln \mathcal{N}\bigl(
    &v_{\mathrm{LOS},\mathrm{obs},j} - v_{\mathrm{LOS},\mathrm{cluster}} \\
    &\mid v_{\mathrm{LOS},\mathrm{model},j},\,
     \sigma_{v_\mathrm{LOS},j}^2 \bigr),
\end{split}
\end{equation}
where $v_{\mathrm{LOS},\mathrm{obs},j}$ is the observed heliocentric LOS
velocity, $v_{\mathrm{LOS},\mathrm{model},j}$ is the LOS velocity predicted by
the orbit model, $\sigma_{v_\mathrm{LOS},j} = \sqrt{\sigma_{v_\star,j}^2 +
\sigma_{v_\mathrm{cluster}}^2}$ is the total uncertainty on $v_{\mathrm{LOS},\mathrm{obs},j}$\footnote{Combining
the per-star measurement uncertainty $\sigma_{v_\star,j}$ with the uncertainty
on the systemic velocity $\sigma_{v_\mathrm{cluster}} =
0.21\,\mathrm{km\,s}^{-1}$; the latter contributes
negligibly given $\sigma_{v_\star,j} = 2.7$ and $4.0\,\mathrm{km\,s}^{-1}$
for stars E and F respectively.}, and $v_{\mathrm{LOS},\mathrm{cluster}} =
232.78\pm0.21\,\mathrm{km\,s}^{-1}$ is the cluster systemic
velocity\footnote{Value and uncertainty taken from the globular cluster
database of H.\ Baumgardt,
\url{https://people.smp.uq.edu.au/HolgerBaumgardt/globular/orbits.html};
see \citet{Baumgardt2018} and \citet{Baumgardt2019} for the original
measurements and methodology.} subtracted to convert to the cluster rest
frame.

The total log-likelihood of the data $\mathbf{d}$ given the model parameters
$\Theta$ is
\begin{multline}
  \ln \mathcal{L}(\mathbf{d} \mid \Theta) = \sum_{i=1}^{N_\star} \Bigl[ \ln
  \mathcal{L}_{\mathrm{pos},i} + \ln \mathcal{L}_{\mathrm{PM},i} + \ln
  \mathcal{L}_{\mathrm{acc},i} \Bigr] \\ + \sum_{j \in
  \{E,F\}} \ln \mathcal{L}_{v_\mathrm{LOS},j}.
  \label{eq:lnlike}
\end{multline}

\subsection{Priors and posterior}
\label{sec:model_priors}

\paragraph{Priors on the orbits.}
Table~\ref{tab:priors} lists all priors. We adopt the same prior for the
orbit of every star: a uniform orbital period,
$P \sim \mathcal{U}(10,\, 5\times10^5)\,\mathrm{yr}$; a thermal eccentricity
distribution, $p(e) \propto e$ on $[0,\, 0.99)$; randomly oriented orbital planes,
with $p(i) \propto \sin i$ and $\omega$ and $\Omega$ uniform on
$[0,\, 2\pi)$; and a random time along the orbit, with the mean anomaly
uniform on $[0,\, 2\pi)$. Together, these priors describe an isotropic
population of stars in a steady state around the IMBH, with a density profile
$\rho \propto r^{-3/2}$ (Appendix~\ref{app:prior}). This is the slope expected
for low-mass stars in a relaxed cusp around a massive black hole when heavier
objects are present, the heaviest following $\rho \propto r^{-7/4}$
\citep{BahcallWolf1977}. Expressed in terms of the position and velocity of a
star, the prior has the same density per unit volume of position and velocity
for all bound orbits within the period range and with $e < 0.99$
(Appendix~\ref{app:prior}). The lower bound on $P$ corresponds to
$a \approx 170\,\mathrm{AU}$ at the inferred mass, much smaller than the inferred
3D distances of all five stars from the IMBH. The upper bound corresponds to
$a \approx 1.1\,\mathrm{pc}$, about twice the sphere of influence
(Section~\ref{sec:orbit_model}), beyond which the mass of the cluster can no
longer be neglected. It also limits how far each star can lie from the IMBH along the
line of sight. Section~\ref{sec:priors} shows that the results change little
for other density slopes, including the single-mass cusp
$\rho \propto r^{-7/4}$ \citep{BahcallWolf1976}, for
other velocity anisotropies, or for an upper period bound half or twice as
large.

\paragraph{Priors on the shared parameters.}
The IMBH mass is given a log-uniform prior, $p(M_\bullet) \propto
1/M_\bullet$ on $[100,\, 10^5]\,\Msun$, so as not to favor any particular
mass scale within this range. We adopt the same upper bound as
\citetalias{Haberle2024}, who exclude larger masses on the basis of
$N$-body models. A mass well above this bound would in any case be difficult
to reconcile with the observed central kinematics of \omegacen, since it would
produce a more pronounced rise in the velocity dispersion profile toward the
center than is observed \citep{Baumgardt2019}. In the baseline fit
(Section~\ref{sec:mass_position}), the posterior density at this upper bound is
about $2\%$ of its peak, and $0.6\%$ of the posterior lies above
$9\times10^4\,\Msun$, so the bound trims only the far upper tail. Section~\ref{sec:priors} shows that a uniform prior on $M_\bullet$ gives
similar results. The adopted parallax prior is $\varpi \sim \mathcal{N}(0.1842,\,
0.0017)\,\mathrm{mas}$ (truncated at zero), based on the distance estimate $d =
5.43 \pm 0.05\,\mathrm{kpc}$ from
\citet{BaumgardtVasiliev2021}. The IMBH position offsets are given wide uniform
priors $\Delta\alpha^*_0,\, \Delta\delta_0 \sim \mathcal{U}(-3000,\,
3000)\,\mathrm{mas}$, which comfortably encompass the center estimates of
\citetalias{Anderson2010} and \citetalias{Haberle2024}.

\paragraph{Selection of the fast stars.}
The five fast stars are not a random draw from the population described by the orbit
priors: \citetalias{Haberle2024} searched a high-quality proper-motion catalog
out to about $90''$ from the cluster center for stars whose plane-of-sky speeds exceed
the central escape velocity of the cluster, $62\,\mathrm{km\,s^{-1}}$, and
found them concentrated within $3''$. The prior of each star is normalized over the
whole population of bound orbits, most of which lie far from the IMBH and move
slowly. A more massive IMBH places a larger fraction of this population at
high speeds, so without accounting for the selection, each observed fast star
would count as evidence for a larger mass. But the stars were picked for being
fast, so their being fast is no evidence for a larger mass. To account for this, we condition the prior of each star on
its selection, replacing the prior density $\pi(\mathbf{s} \mid M_\bullet)$ of
its state $\mathbf{s} = (\mathbf{x}, \mathbf{v})$, its 3D position and
velocity relative to the IMBH, by
\begin{equation}
  p(\mathbf{s} \mid M_\bullet, \varpi, \mathrm{selected}) =
  \frac{\pi(\mathbf{s} \mid M_\bullet)}{P_F(M_\bullet, \varpi)},
  \label{eq:selection}
\end{equation}
for states that pass the velocity selection, and zero for the others. Here $P_F$ is
the fraction of the prior population that passes the velocity selection, i.e., the prior
probability that a star moves faster than
$62\,\mathrm{km\,s^{-1}}$ on the sky. Assuming it is bound to the IMBH, such a star lies
within a projected distance $2GM_\bullet/(62\,\mathrm{km\,s^{-1}})^2$ of it,
which is at most $8.5''$ for masses up to the upper bound of the mass prior,
$10^5\,\Msun$. We therefore count the stars within a radius at least this
large, which is equivalent to counting them over the full searched field. We compute $P_F$ for each IMBH mass and parallax from a single
set of $2\times10^8$ stars drawn from the population prior, counting the
fraction that passes the selection. For a given period, eccentricity, phase,
and orientation, multiplying the IMBH mass by a factor $k$ multiplies the
distance of the star from the IMBH and its speed by $k^{1/3}$, while the
parallax only converts the selection cuts from angles into physical units.
The same draws therefore serve every mass and parallax. We
apply the speed cut without measurement errors, whereas the real selection was
made on measured speeds; with proper-motion errors of a few percent, this
matters little.

The conditioning above renormalizes the prior of each star over the
states in which it could have been selected. Without it, the prior probability
that a star is fast is small at any mass, but larger for a more massive IMBH,
simply because a larger fraction of the stars around a more massive IMBH are
fast. Each of the
five stars would then favor larger masses by the factor
$P_F(M_\bullet, \varpi)$, whatever its actual motion. Dividing by $P_F$
removes this factor, so the mass is constrained by how the stars move (their
speeds relative to their projected distances, the directions of their
motions, and their accelerations) rather than by the fact that they were
selected for being fast. The tests on mock data (Section~\ref{sec:mocks})
confirm this: with the conditioning, the true mass and the orbital elements
are recovered without bias, whereas without it the median mass is $29\%$ too
high.

\begin{table}[!tbp]
  \centering
  \caption{Prior distributions. The same orbit priors are used for every star
  and are conditioned on the selection of the stars
  (Equation~\ref{eq:selection}).}
  \label{tab:priors}
  \begin{tabular}{lll}
    \hline
    Parameter & Prior & Description \\
    \hline
    \multicolumn{3}{l}{\textit{System-level}} \\
    $M_\bullet$ ($\Msun$) & $p \propto 1/M_\bullet$ on $[100,\; 10^5]$ & IMBH mass \\
    $\varpi$ (mas) & $\mathcal{N}^+(\mu=0.1842,\, \sigma=0.0017)$ & Parallax \\
    $\Delta\alpha^*_0$ (mas) & $\mathcal{U}(-3000,\, 3000)$ & IMBH RA offset \\
    $\Delta\delta_0$ (mas) & $\mathcal{U}(-3000,\, 3000)$ & IMBH Dec offset \\
    \hline
    \multicolumn{3}{l}{\textit{Per-star orbit}} \\
    $P$ (yr) & $\mathcal{U}(10,\; 5\times10^5)$ & Orbital period \\
    $e$ & $p(e) \propto e$ on $[0,\; 0.99)$ & Eccentricity \\
    $i$ (rad) & $p(i) \propto \sin i$ on $[0,\, \pi]$ & Inclination \\
    $\omega$ (rad) & $\mathcal{U}(0,\, 2\pi)$ & \parbox[t]{2.3cm}{\raggedright Argument of\\pericenter\strut} \\
    $\Omega$ (rad) & $\mathcal{U}(0,\, 2\pi)$ & \parbox[t]{2.3cm}{\raggedright Longitude of\\ascending node\strut} \\
    $\ell$ (rad) & $\mathcal{U}(0,\, 2\pi)$ & \parbox[t]{2.3cm}{\raggedright Mean anomaly\\at $t_0$\strut} \\[3pt]
    \hline
  \end{tabular}
\end{table}

Combining the likelihood (Equation~\ref{eq:lnlike}) with the priors above and
marginalizing over the position and velocity $\mathbf{s}_i$ of each star, the
posterior of the IMBH mass, the parallax, and the IMBH offsets is
\begin{multline}
  p(M_\bullet, \varpi, \Delta\alpha^*_0, \Delta\delta_0 \mid \mathbf{d})
  \propto \pi(M_\bullet)\,\pi(\varpi)\,\pi(\Delta\alpha^*_0)\,\pi(\Delta\delta_0)
  \\ \times \prod_{i=1}^{N_\star} \int
  \mathcal{L}_i(\mathbf{d}_i \mid \mathbf{s}_i, M_\bullet, \varpi,
  \Delta\alpha^*_0, \Delta\delta_0)\,
  \frac{\pi(\mathbf{s}_i \mid M_\bullet)}{P_F(M_\bullet, \varpi)}\,
  \mathrm{d}^6\mathbf{s}_i ,
  \label{eq:lnpost}
\end{multline}
where $\mathbf{d}_i$ are the data of star $i$, $\ln\mathcal{L}_i$ is the
sum of its terms in Equation~\ref{eq:lnlike} (including the LOS velocity term
for stars E and F), and
$\pi(\mathbf{s}_i \mid M_\bullet)$ is the orbit prior expressed in position
and velocity (Appendix~\ref{app:prior}). We integrate in position and
velocity rather than in the orbital elements because the data constrain four
of the six components tightly (the sky position and the proper motion components) so
that each integral runs mainly over $z$ and $v_z$. Section~\ref{sec:grid}
describes how we evaluate these integrals, including the measurement
uncertainties of the other four components.

\subsection{Computing the posterior}
\label{sec:grid}

For fixed values of $M_\bullet$, $\varpi$, and the IMBH offsets, the orbits of
the stars are independent, so the posterior (Equation~\ref{eq:lnpost}) requires one
integral per star. The positions of the stars are measured to $0.5$\,mas,
far more precisely than the IMBH position is constrained, so we fix the sky
position of each star at its measured value. We integrate over the proper
motion of each star within its measurement uncertainties, using three
Gauss--Hermite nodes per component, and over its LOS offset $z$ and velocity
$v_z$ by adaptive cubature, over the region of bound orbits allowed by the
priors ($10 \le P \le 5\times10^5$\,yr, $e < 0.99$). For stars E and F,
$v_z$ is integrated within $\pm8\sigma$ of the measured LOS velocity.

We evaluate the posterior on a grid, in two stages. The first stage covers
the full prior range of the IMBH offsets in steps of $100$\,mas, with 32
logarithmically spaced masses and the central parallax, to locate every region where the posterior is
not negligible; the $100$\,mas spacing is several times smaller than the
uncertainties of the offsets ($260$--$440$\,mas; Section~\ref{sec:mass_position}). The second stage refines these regions in
steps of $50$\,mas, with 66 logarithmically spaced masses and three
Gauss--Hermite nodes for the parallax. Both stages span masses from
$2\times10^4$ to $10^5\,\Msun$. Below this range no position of the IMBH
allows all five stars to be bound, and the posterior in the lowest mass bin
is zero. Less than $10^{-7}$ of the posterior probability lies at the edge of
the refined region, so the region contains essentially all of it.

To describe the orbits and make predictions, we also draw samples from the
joint posterior of the IMBH parameters and the positions and velocities of
all five stars, by sampling-importance-resampling. We propose the IMBH
parameters from the grid posterior and the unknowns of each star from a
piecewise-constant approximation of the integrand of its integral in
Equation~\ref{eq:lnpost}, weight each proposal by
the ratio of the posterior to the proposal density, and resample. The
$40{,}000$ weighted proposals have an effective sample size of $77\%$ of the number of proposals, and we resample $4000$
equally weighted draws from them, few enough that almost none is drawn twice.
Their mass distribution agrees with the grid posterior to better than $1\%$ in the median and the
$99\%$ lower limit. The orbital elements of each draw follow from its
position and velocity. These draws give the orbits and predicted LOS
velocities of Section~\ref{sec:orbits} and the acceleration forecasts of
Section~\ref{sec:forecast}.

We verified this computation with the Bayesian orbit-fitting package
\octofitter \citep{Thompson2023a}, originally developed for exoplanet orbits.
We extended it with a free IMBH position and with likelihoods for proper
motions and accelerations, in a customized
fork\footnote{\url{https://github.com/vincent-hb/Octofitter_imbh.jl}.} that samples the posterior with the
parallel-tempering algorithm of Pigeons.jl \citep{syed2021, surjanovic2022,
surjanovic2025}. The orbit of every posterior draw, solved with the orbit
routines of \octofitter, reproduces the position and velocity of the draw to
a relative precision of $10^{-12}$, and the prior density in position and
velocity derived in Appendix~\ref{app:prior} matches the distribution of the
positions and velocities of $2\times10^8$ orbits drawn from the priors on the
orbital elements. At fixed IMBH mass, parallax, and position,
the integral of each star agrees with the evidence $Z$ of a one-star
\octofitter fit with these parameters held at the same values, for stars A,
C, D, and F, to within the scatter between repeated \octofitter runs, about a
factor of $2.7$
($\Delta\ln Z \approx 1$). For
star E, whose posterior at some IMBH positions lies close to the
$e = 0.99$ bound, the sampler is unreliable, while sums over dense grids
agree with the cubature to $10^{-5}$. Sampling all five stars jointly with
\octofitter explores the posterior incompletely, because it extends along a
broad ridge in the IMBH position, which is why we compute it on a grid.

\section{Results: IMBH constraints and stellar orbits}
\label{sec:results}

We now present the results of our main fit to the five fast-moving stars (A, C, D, E, F),
which we refer to throughout as the \emph{baseline} fit. Alongside it we
computed a set of variations, each changing one element of the analysis: five
\emph{leave-one-out} fits, each omitting a single star; a fit without the LOS
velocities of stars E and F; a fit without the accelerations; fits that add
stars B and G; and fits with different priors. Table~\ref{tab:system}
(Appendix~\ref{app:fits}) lists the inferred IMBH parameters of all of them.
Section~\ref{sec:priors} compares them and discusses how sensitive the results
are to these choices.

\subsection{IMBH mass and position}
\label{sec:mass_position}

\begin{figure}[!tbp]
  \centering
  \includegraphics[width=\columnwidth]{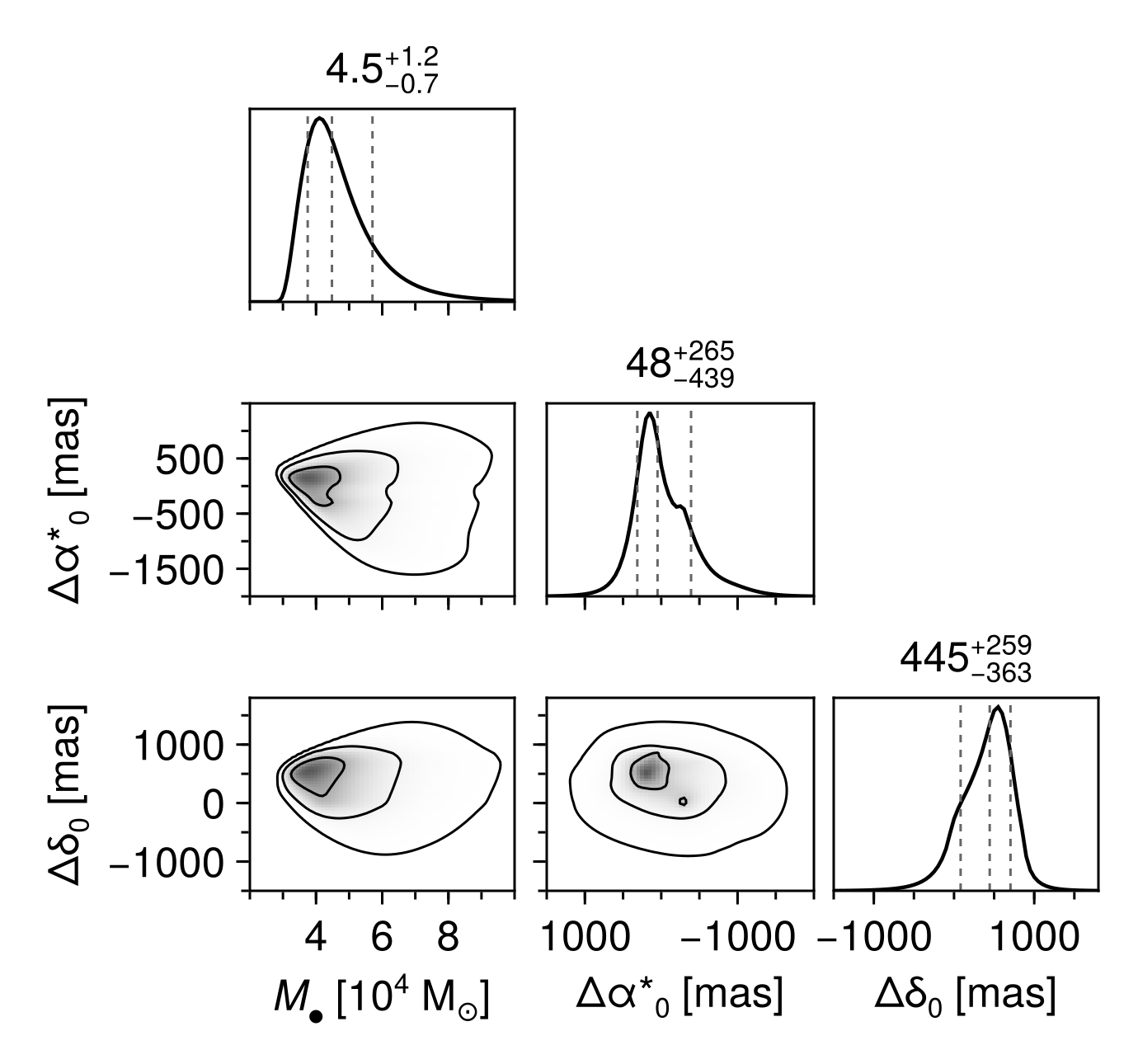}
  \caption{Joint posterior of the IMBH mass and the two position offsets for
  the baseline fit, computed on the grid (Section~\ref{sec:grid}). Diagonal panels
  show the marginal distributions with the median and the 16th and 84th
  percentiles marked; off-diagonal panels show the pairwise joint
  distributions. In the second column, $\Delta\alpha^*_0$ increases to the left
  (east), as on the sky. The parallax is not shown: its posterior reproduces
  its prior (Table~\ref{tab:priors}).}
  \label{fig:corner_system}
\end{figure}

\begin{figure}[!tbp]
  \centering
  \includegraphics[width=\columnwidth]{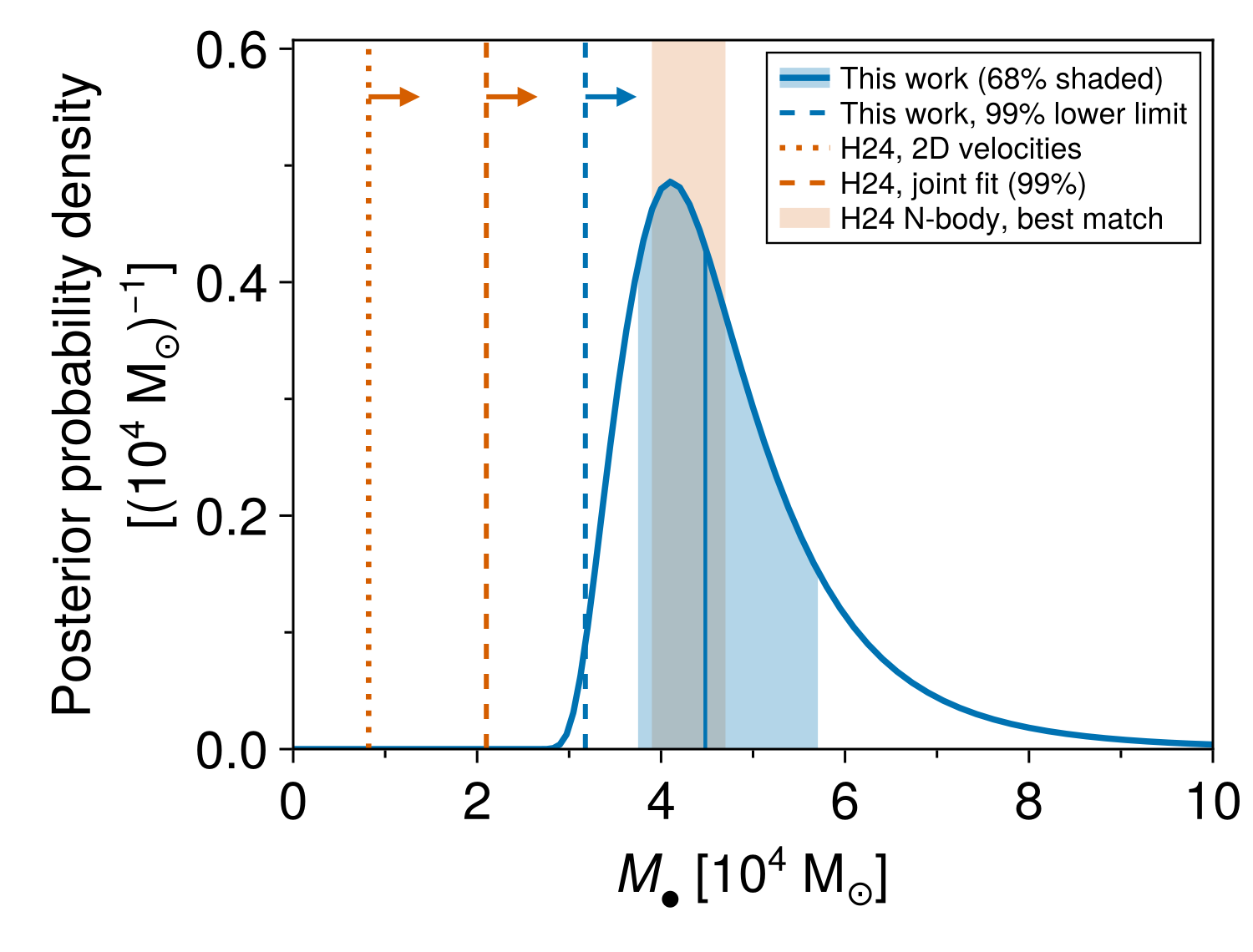}
  \caption{Posterior of the IMBH mass for the baseline fit (blue curve), with
  its median (solid line), $68\%$ credible interval (shaded), and $99\%$ lower
  limit (dashed blue line, $3.2\times10^4\,\Msun$). The orange lines mark the
  lower limits of \citetalias{Haberle2024}: $8{,}200\,\Msun$ from the 2D
  velocities alone (dotted) and $21{,}000\,\Msun$ at $99\%$ confidence from
  their joint fit including the accelerations (dashed). Arrows indicate that
  these are lower limits. The orange band spans the $N$-body models of
  \citetalias{Haberle2024} with IMBH masses of $39{,}000$ and
  $47{,}000\,\Msun$, which best match the observed fast-moving stars.}
  \label{fig:mass}
\end{figure}

For the baseline fit, Figure~\ref{fig:corner_system} shows the joint
posterior of the IMBH mass and offsets, and
Figure~\ref{fig:posteriors} (Appendix~\ref{app:corner}) the posteriors of the
orbital elements of each star. Throughout, we quote posterior medians with
$68\%$ credible intervals, defined by the 16th and 84th percentiles of the
marginal posterior. The inferred IMBH mass is
$M_\bullet = 4.5^{+1.2}_{-0.7}\times10^4\,\Msun$.
Figure~\ref{fig:mass} compares this posterior with the results of
\citetalias{Haberle2024}. This is our best estimate
assuming the stars are among the fastest members of an isotropic population
orbiting the IMBH, selected by their speed on the sky. For the other
population models we tested, which the data do not distinguish, the median
changes by at most $7\%$ (Section~\ref{sec:priors}). The
posterior is asymmetric: it rises steeply above $3\times10^4\,\Msun$ and
declines more gradually toward higher masses, to about $2\%$ of its peak at
the upper bound of the prior, $10^5\,\Msun$.

The steep lower side is set by the requirement that every star be bound to
the IMBH (Section~\ref{sec:disc_mass}). The one-sided $99\%$ credible lower
limit, $M_\bullet > 3.2\times10^4\,\Msun$ ($3.4\times10^4\,\Msun$ at $95\%$),
is our most robust result. It stays between $2.8$ and $3.4\times10^4\,\Msun$ in
all the variations of Section~\ref{sec:priors}. \citetalias{Haberle2024} quote a
$99\%$ lower limit of $2.1\times10^4\,\Msun$ from their joint fit. Note that the two
limits rest on different conditions and are not in contradiction: \citetalias{Haberle2024} require the
IMBH to keep the stars bound to the cluster, subtracting in quadrature the
escape velocity of the cluster alone, $62\,\mathrm{km\,s^{-1}}$, from the speed of each star,
whereas we require each star to be bound to the IMBH alone. The difference
matters most for stars E and F, whose plane-of-sky speeds ($67$--$70\,\mathrm{km\,s^{-1}}$)
barely exceed $62\,\mathrm{km\,s^{-1}}$: they hardly constrain the lower limit of
\citetalias{Haberle2024}, whereas star F in particular drives ours (Section~\ref{sec:disc_mass}).

We infer that the IMBH lies at $(\Delta\alpha^*_0,\, \Delta\delta_0) =
(+0.05^{+0.27}_{-0.44},\, +0.44^{+0.26}_{-0.36})''$ from the
\citetalias{Anderson2010} center, consistent with that center within
$1.2\sigma$. Leaving out any one star moves it by at most $0.34''$, within these
uncertainties (Section~\ref{sec:priors}). A single star constrains the IMBH position only weakly,
since a range of positions can be matched by adjusting the orientation of its
orbit and its unknown LOS offset. It is the requirement that all stars
orbit the same point that constrains the IMBH position to within these
uncertainties.

The joint posterior (Figure~\ref{fig:corner_system}) shows a weak
anticorrelation between the mass and $\Delta\alpha^*_0$: solutions that place
the IMBH more than $0.5''$ west of the \citetalias{Anderson2010} center have
a median mass of $5.5\times10^4\,\Msun$, compared with $4.4\times10^4\,\Msun$
for the others. Moving the IMBH west increases the projected separations of
the eastern stars E and F, and with them the mass needed to keep these stars
bound.

Table~\ref{tab:centers} gives the corresponding absolute coordinates and
compares this position with recent determinations of the cluster center, and
Figure~\ref{fig:imbh_position} shows the position posterior overlaid on the
sky positions and proper-motion vectors of the five stars. The IMBH lies
$0.45''$ almost due north of the \citetalias{Anderson2010} star-count center,
$0.37''$ from the star-count center of \citet{Goldsbury2010}, and $0.60''$
from the MCMC position of \citetalias{Haberle2024}
(Section~\ref{sec:discussion_position}). All of these determinations agree
within their uncertainties, and all are consistent with the
\citetalias{Anderson2010} kinematic center, whose own uncertainty is about
$2''$. Older determinations, which placed
the center $12''$--$16''$ further west \citep{Harris1996, vanLeeuwen2000,
Noyola2008}, were ruled out by the analysis of \citetalias{Anderson2010}.

\begin{figure*}[!tbp]
  \centering
  \includegraphics[width=\textwidth]{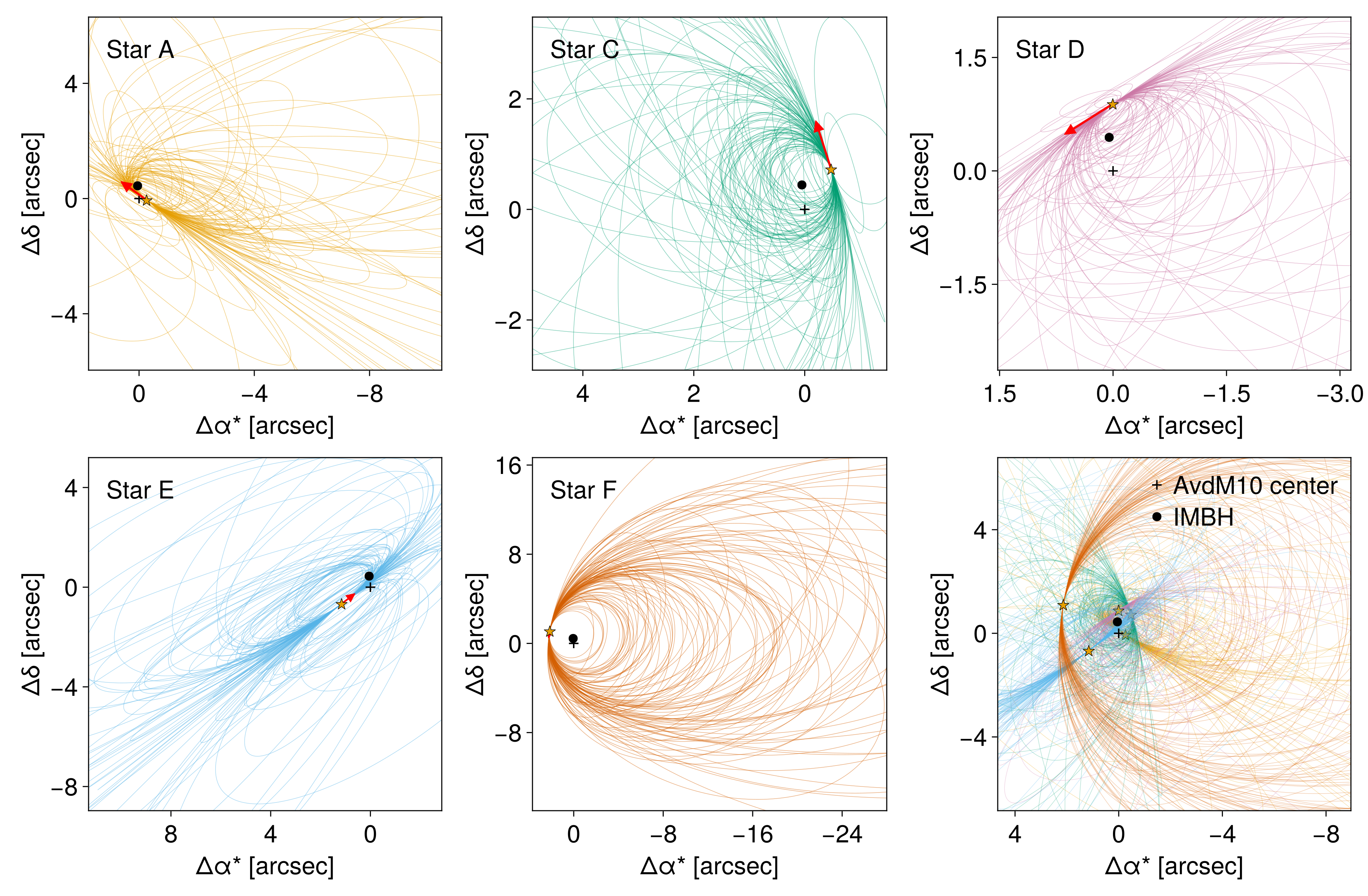}
  \caption{Orbits of the five fast-moving stars (A, C, D, E, F) projected onto
  the plane of the sky, for the baseline fit. Each panel shows 100 orbits drawn from the posterior (colored curves), the
  observed sky-plane position of the star (star symbol), and the direction of
  the observed proper motion (red arrow). The filled circle marks the inferred
  IMBH position (median) and the cross the \citetalias{Anderson2010} center.
  The bottom-right panel overlays all five stars.}
  \label{fig:orbit_panels}
\end{figure*}

\begin{table}[!htbp]
  \centering
  \caption{Recent determinations of the center of \omegacen, as offsets
  from the \citetalias{Anderson2010} star-count center ($\alpha =
  13^{\rm h}26^{\rm m}47\fs24$, $\delta = -47\arcdeg28\arcmin46\farcs45$;
  J2000), which defines the origin of our reference frame. Positive
  $\Delta\alpha^*$ is east. The quoted uncertainties are those of each
  determination relative to this fixed origin; they do not include the
  uncertainty on the \citetalias{Anderson2010} star-count center itself, estimated at $\sim\!1''$ in
  each coordinate.}
  \label{tab:centers}
  \footnotesize
  \begin{tabular}{lccc}
    \hline
    Determination & $\Delta\alpha^*$ ($''$) & $\Delta\delta$ ($''$) & $\Delta r$ ($''$) \\
    \hline
    \citetalias{Anderson2010} (kinematic) & $0.0 \pm 1.9$ & $-0.9 \pm 2.4$ & $0.9$ \\
    \citet{Goldsbury2010}\tablenotemark{a} & $+0.41$ & $+0.35$ & $0.53$ \\
    \citetalias{Haberle2024} (MCMC)\tablenotemark{b} & $+0.65^{+1.18}_{-0.65}$ & $+0.42^{+0.42}_{-0.95}$ & $0.77$ \\[2pt]
    This work (IMBH)\tablenotemark{c} & $+0.05^{+0.27}_{-0.44}$ & $+0.44^{+0.26}_{-0.36}$ & $0.45$ \\
    \hline
  \end{tabular}
  \tablenotetext{a}{Star-count center. \citet{Goldsbury2010}
  quote an uncertainty of $0.1''$, estimated from the scatter of their
  isodensity-contour centers; it does not include the uncertainty of the
  absolute astrometric calibration.}
  \tablenotetext{b}{Converted from the offsets
  $\Delta x = -0.017^{+0.017}_{-0.031}$~pc and
  $\Delta y = +0.011^{+0.011}_{-0.025}$~pc quoted by
  \citetalias{Haberle2024} for their MCMC position, at a distance of
  $5.43$~kpc and with their $x$ axis increasing to the west.}
  \tablenotetext{c}{In absolute coordinates (J2000), $\alpha =
  13^{\rm h}26^{\rm m}47\fs245$, $\delta = -47\arcdeg28\arcmin46\farcs01$,
  with the uncertainties listed in the table.}
\end{table}

\begin{table*}[!tbp]
  \centering
  \caption{Orbital elements and derived quantities of the five stars (median
  and $68\%$ credible interval), from the posterior draws of the baseline fit.
  They describe one joint model, in which all stars share the IMBH mass and
  position, not independent orbit determinations. Here $|z|$ and
  $r_\mathrm{3D}$ are the LOS and 3D separations of each star from the IMBH at
  the reference epoch, $\phi_r$ is its radial phase (0 at pericenter, 1 at
  apocenter; Section~\ref{sec:orbits}), and
  $v/v_\mathrm{esc}$ is its speed relative to the local escape speed from the
  IMBH. The posteriors of $a$, $r_\mathrm{apo}$, and $P$ are
  broad and skewed toward large values (Figure~\ref{fig:posteriors}). The
  longitude of the ascending node $\Omega$ and the argument of pericenter
  $\omega$ are not listed: for stars A, C, and D, which have no measured LOS
  velocity, changing the signs of $z$ and $v_\mathrm{LOS}$ leaves the data
  unchanged and shifts $\Omega$ and $\omega$, and $\omega$ is poorly
  constrained for all stars.}
  \label{tab:orbits}
  \setlength{\tabcolsep}{4pt}
  \begin{tabular}{lcccccccccccc}
    \hline
    Star & $e$ & $i$ & $a$ & $r_\mathrm{peri}$ & $r_\mathrm{apo}$ & $|z|$ & $r_\mathrm{3D}$ & $\phi_r$ & $v/v_\mathrm{esc}$ & $v_\mathrm{peri}$ & $v_\mathrm{LOS}$ & $P$ \\
    \cmidrule(r){4-8}\cmidrule(l){11-12}
     & & ($\degr$) & \multicolumn{5}{c}{($10^3$\,AU)} & & & \multicolumn{2}{c}{(km\,s$^{-1}$)} & ($10^3$\,yr) \\
    \hline
    A & $0.89^{+0.08}_{-0.25}$ & $112^{+32}_{-25}$ & $19.6^{+35.4}_{-11.7}$ & $2.6^{+2.1}_{-1.6}$ & $37^{+71}_{-23}$ & $2.9^{+1.7}_{-1.7}$ & $4.8^{+1.3}_{-0.9}$ & $0.06^{+0.11}_{-0.05}$ & $0.93^{+0.04}_{-0.08}$ & $167^{+113}_{-42}$ & $24^{+27}_{-17}$\tablenotemark{\dag} & $12.8^{+47.9}_{-9.5}$ \\[2pt]
    C & $0.64^{+0.24}_{-0.31}$ & $51^{+27}_{-21}$ & $10.8^{+25.4}_{-5.9}$ & $4.2^{+2.1}_{-2.1}$ & $17^{+49}_{-10}$ & $3.2^{+2.6}_{-2.1}$ & $5.3^{+2.1}_{-1.4}$ & $0.05^{+0.31}_{-0.05}$ & $0.86^{+0.09}_{-0.12}$ & $119^{+61}_{-19}$ & $32^{+35}_{-23}$\tablenotemark{\dag} & $5.2^{+26.3}_{-3.6}$ \\[2pt]
    D & $0.65^{+0.24}_{-0.31}$ & $66^{+18}_{-23}$ & $7.1^{+19.0}_{-4.4}$ & $3.0^{+4.6}_{-2.3}$ & $11^{+35}_{-6}$ & $3.2^{+4.5}_{-2.0}$ & $5.1^{+3.8}_{-2.2}$ & $0.24^{+0.54}_{-0.22}$ & $0.79^{+0.14}_{-0.19}$ & $143^{+189}_{-52}$ & $42^{+45}_{-29}$\tablenotemark{\dag} & $2.8^{+16.5}_{-2.1}$ \\[2pt]
    E & $0.90^{+0.07}_{-0.17}$ & $81^{+19}_{-19}$ & $31^{+53}_{-15}$ & $3.8^{+6.4}_{-2.9}$ & $57^{+101}_{-29}$ & $6.5^{+4.2}_{-4.3}$ & $11.2^{+3.0}_{-2.0}$ & $0.12^{+0.16}_{-0.10}$ & $0.90^{+0.06}_{-0.08}$ & $141^{+153}_{-57}$ & $+28.7^{+2.6}_{-2.7}$ & $26^{+85}_{-17}$ \\[2pt]
    F & $0.70^{+0.17}_{-0.27}$ & $25^{+21}_{-16}$ & $47^{+67}_{-25}$ & $13.6^{+3.4}_{-2.1}$ & $79^{+132}_{-47}$ & $5.5^{+6.1}_{-3.8}$ & $14.1^{+3.4}_{-2.2}$ & $0.00^{+0.03}_{-0.00}$ & $0.92^{+0.05}_{-0.08}$ & $68.6^{+2.5}_{-1.3}$ & $-0.3^{+4.0}_{-4.0}$ & $48^{+134}_{-33}$ \\
    \hline
  \end{tabular}
  \tablenotetext{\dag}{Entry is $|v_\mathrm{LOS}|$: for stars A, C, and D the
  sign of $v_\mathrm{LOS}$ is not determined (see the caption).}
\end{table*}

\subsection{Stellar orbits}
\label{sec:orbits}

Table~\ref{tab:orbits} gives the median and $68\%$ interval of the orbital
elements and related quantities of each star, and
Figure~\ref{fig:orbit_panels} shows orbits drawn from the posterior, projected on the sky. All five stars are inferred to be on
eccentric orbits (median $e = 0.64$--$0.90$) and to be seen much closer to
pericenter than to apocenter. Their median radial phase is $0.00$--$0.24$, where
$\phi_r = (r_\mathrm{3D} - r_\mathrm{peri})/(r_\mathrm{apo} - r_\mathrm{peri})$
is 0 at pericenter and 1 at apocenter. They move at $79$--$93\%$ of the local escape speed from
the IMBH. These eccentricities depend on the velocity anisotropy assumed for the
prior population: for
$\beta \approx -0.3$ and $+0.3$ (Section~\ref{sec:priors}) the medians range
over $0.59$--$0.86$ and $0.74$--$0.95$, whereas the radial phases change by at
most $0.05$.
Their present 3D distances from the IMBH, $4.8$--$5.3\times10^3$~AU
for A, C, and D and $1.1$--$1.4\times10^4$~AU for E and F, are relatively well
constrained. Their semi-major axes and
periods are not: the $68\%$ intervals of $P$ span more than an order of magnitude, from $\sim\!10^3$ to
$\sim\!10^5$~yr. Even the shortest periods are far longer than the 21-year
\HST baseline, which covers less than $1\%$ of the median period of every
star. That stars selected for their high speeds are found on eccentric orbits
near pericenter is expected: a star moving close to the local escape speed
has a semi-major axis much larger than its present distance, and since its
pericenter can be no larger than that distance, its orbit must be eccentric
and seen near pericenter.

None of the posterior pericenter distances approach the tidal disruption
radius for main-sequence stars ($r_\mathrm{tidal} \approx 0.2$~AU), so none of the five stars is
at risk of tidal disruption at pericenter.

\begin{figure*}[!tbp]
  \centering
  \includegraphics[width=0.85\textwidth]{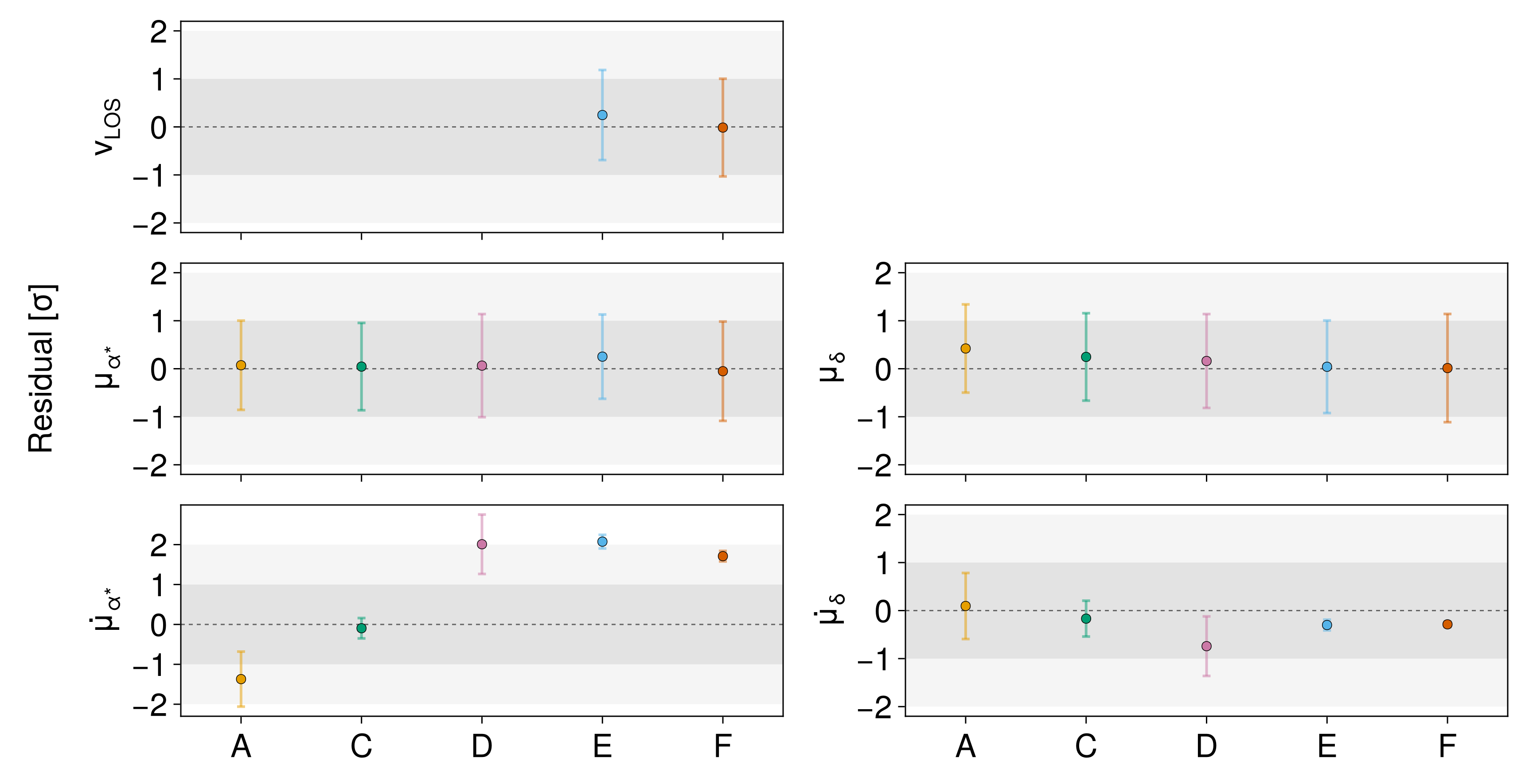}
  \caption{Residuals of the baseline fit, as
  $(\mathrm{observed} - \mathrm{median\ prediction})/\sigma_\mathrm{obs}$, for
  the proper motions ($\mu_{\alpha^*}$, $\mu_\delta$), the accelerations
  ($\dot\mu_{\alpha^*}$, $\dot\mu_\delta$), and the LOS velocities of stars E
  and F. Shaded bands mark $\pm1\sigma$ and $\pm2\sigma$.
  Error bars show the spread of the model prediction across the posterior
  draws, in units of the measurement uncertainty; they are not the
  measurement uncertainty, which has been divided out.}
  \label{fig:residuals}
\end{figure*}

Figure~\ref{fig:residuals} shows the residuals of the proper motions,
accelerations, and LOS velocities, as the difference between the measurement
and the median model prediction in units of the measurement uncertainty. The
sky positions are matched exactly: with uncertainties of only $0.5$\,mas, the
grid fixes each star at its measured position (Section~\ref{sec:grid}). The
proper motions and the LOS velocities of
stars E and F are reproduced to within $0.3\sigma$. The accelerations are matched less well: the
right-ascension components of stars D, E, and F lie $1.7$--$2.1\sigma$ above
the model and that of star A $1.4\sigma$ below. We discuss the acceleration residuals in
Section~\ref{sec:forecast}.

The $v_\mathrm{LOS}$ column of Table~\ref{tab:orbits} gives the LOS velocity
of each star at the reference epoch, relative to the cluster systemic velocity. For
stars A, C, and D, which have no published LOS velocities yet, the model predicts
magnitudes of $24^{+27}_{-17}$, $32^{+35}_{-23}$, and
$42^{+45}_{-29}\,\mathrm{km\,s^{-1}}$, with either sign equally likely. These
predictions can be tested with
the upcoming LOS velocities of the fast-moving stars from the JWST NIRSpec program
GO-5137 (PI: A. Seth), which aims for a precision of about
$5\,\mathrm{km\,s^{-1}}$ (K. Goold et al., in preparation).

For a star without a measured LOS velocity, changing the signs of $z$ and
$v_\mathrm{LOS}$ leaves its sky position, proper motion, sky-plane
acceleration, and prior probability unchanged. The posteriors of $z$
and $v_\mathrm{LOS}$ of stars A, C, and D are therefore symmetric about zero,
and $\Omega$ and $\omega$ take two values related by this reflection; the
inclination and the other quantities in Table~\ref{tab:orbits} are
unaffected. For stars E and F, the measured LOS velocity fixes the sign of
$v_\mathrm{LOS}$ but not that of $z$.

\subsection{Sensitivity to the sample and priors}
\label{sec:priors}

\begin{figure*}[!tbp]
  \centering
  \includegraphics[width=\textwidth]{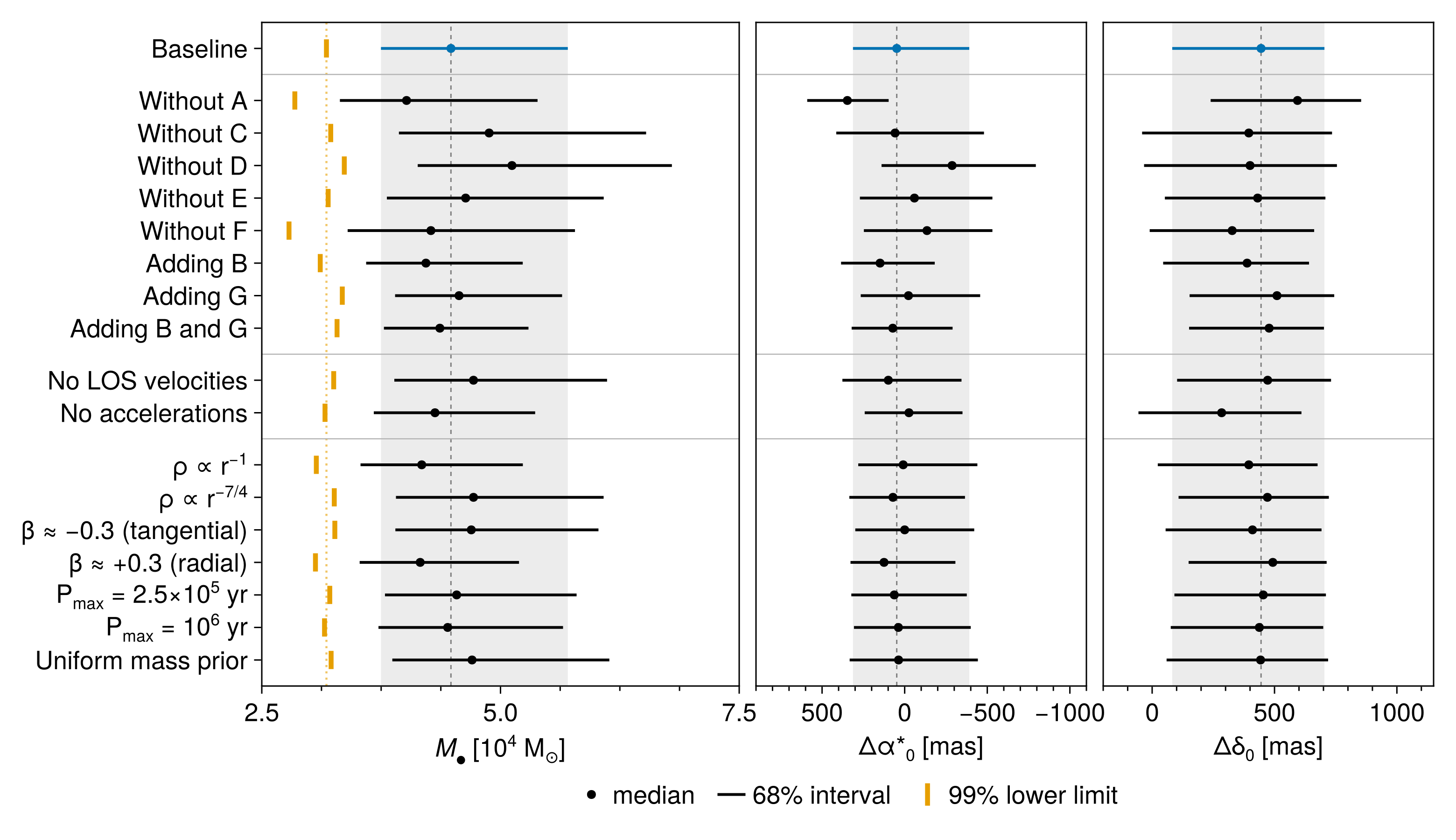}
  \caption{IMBH mass (left) and position offsets from the
  \citetalias{Anderson2010} center (middle and right) for the baseline fit (top,
  blue) and each variation of Section~\ref{sec:priors}: leaving out or adding
  stars, removing a type of data, and changing the prior population of the stars
  (density slope and velocity anisotropy), the period bound, or the mass
  prior. Points mark
  the posterior medians and horizontal lines the $68\%$ intervals; the orange
  ticks mark the $99\%$ lower limit on the mass. The gray bands and dashed
  lines show the $68\%$ interval and median of the baseline fit, and the dotted
  orange line its $99\%$ lower limit. $\Delta\alpha^*_0$ increases to the left (east),
  as on the sky. All fits except the one labeled ``No accelerations'' include
  the accelerations. The values are listed in Table~\ref{tab:system}.}
  \label{fig:variants}
\end{figure*}

Figure~\ref{fig:variants} summarizes the inferred IMBH mass and position in every
variation discussed in this section. Across all of them, the $99\%$ lower
limit stays between $2.8$ and $3.4\times10^4\,\Msun$, while the median mass
ranges from $4.0$ to $5.1\times10^4\,\Msun$, and the median position moves
by at most $0.34''$ (for the fit without star D) from that of the baseline fit.

\paragraph{Leave-one-out fits.}
To test whether any single star dominates the result, we repeat the
calculation five times, each time leaving out one star
(Figure~\ref{fig:variants} and Table~\ref{tab:system}). The median mass ranges from $4.0\times10^4\,\Msun$
(without A) to $5.1\times10^4\,\Msun$ (without D), always within the $68\%$
interval of the baseline fit, and the $99\%$ lower limit from $2.8\times10^4$
(without F) to $3.4\times10^4\,\Msun$ (without D). Because these five fits share most of
their stars, we measure their scatter with the jackknife estimator
\begin{equation}
  \sigma_\mathrm{jk} = \left[\frac{n-1}{n}\sum_{i=1}^{n}
    \left(q_i - \bar{q}\right)^2\right]^{1/2},
  \label{eq:jackknife}
\end{equation}
where $n = 5$, $q_i$ is the median of a quantity in the fit without star $i$,
and $\bar{q}$ the mean of the five. It gives $\sigma_\mathrm{jk} = 0.8\times10^4\,\Msun$ for the
mass, and $0.43''$ and $0.18''$ for $\Delta\alpha^*_0$ and $\Delta\delta_0$, comparable to the
statistical uncertainties of the baseline fit. The scatter between the fits
is thus comparable to the posterior width, so the uncertainties of the
baseline fit already account for the variation between stars, and we do not
add a separate sample term to them. Because our orbit model allows only bound orbits, a star
passing through on an unbound orbit may bias the mass upward; the leave-one-out
fits bound this effect for any one star (Section~\ref{sec:disc_mass}).

\paragraph{Line-of-sight velocities.}
Without the measured LOS velocities of stars E and F, the median mass rises
by $5\%$, to $4.7\times10^4\,\Msun$, and the $99\%$ lower limit by $2\%$.

\begin{figure}[!tbp]
  \centering
  \includegraphics[width=3.3in]{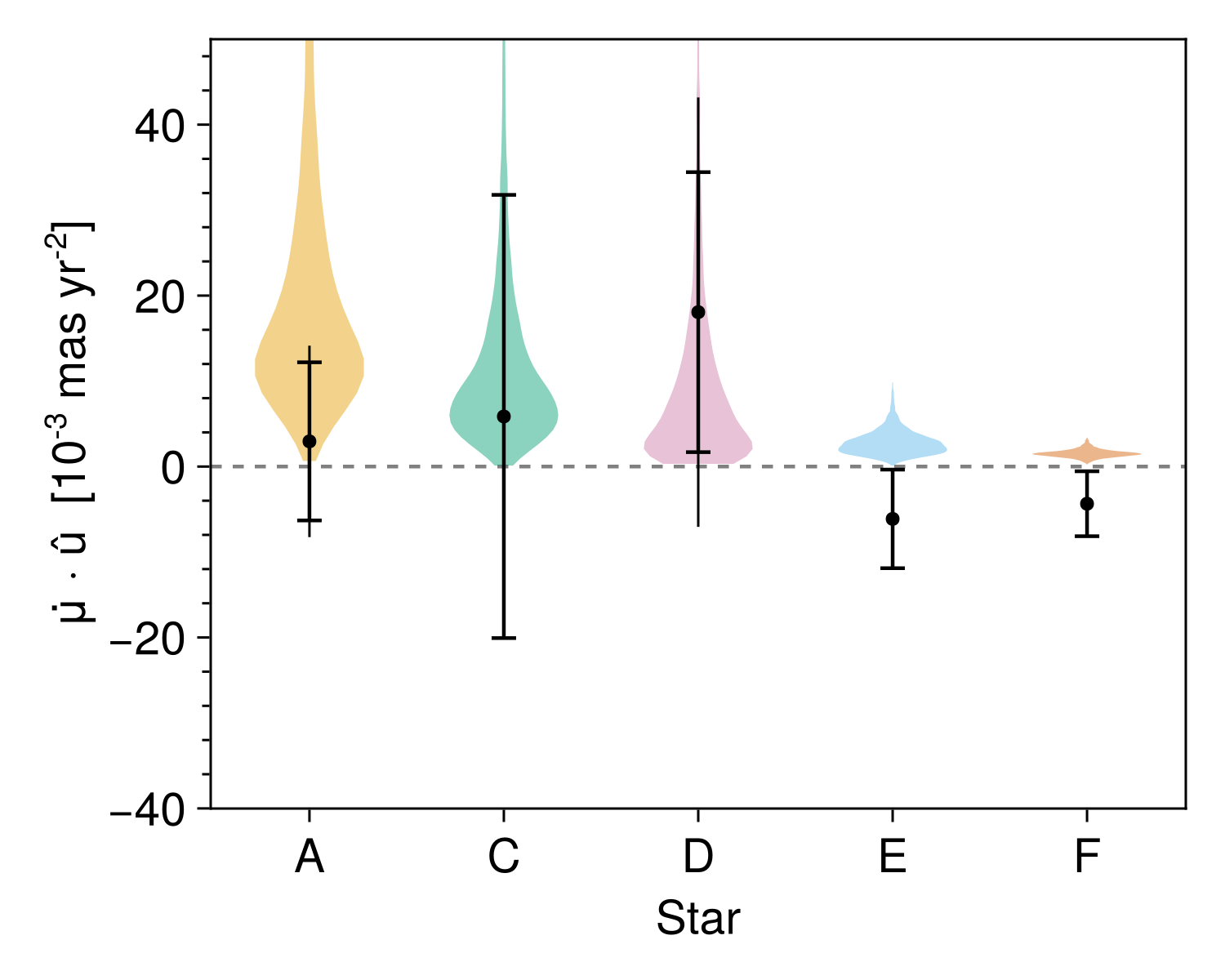}
  \caption{Acceleration posterior predictive check, for the fit without
           accelerations (Section~\ref{sec:priors}). For each star, the black
           point is the measured on-sky acceleration projected
           onto the direction from the star toward the IMBH,
           $\dot{\boldsymbol{\mu}}_\mathrm{meas}\cdot\hat{\mathbf{u}}$, evaluated for every
           posterior sample and shown as the posterior median. The capped inner
           bar is the $1\sigma$ measurement uncertainty propagated through the
           projection; the outer bar adds in quadrature the spread of the
           projection itself across the posterior, which arises because
           $\hat{\mathbf{u}}$ depends on the inferred IMBH position and is
           largest for the stars closest to it in projection. The colored
           violin is the corresponding
           quantity predicted by this fit, which is positive by
           construction because the model acceleration is directed toward the
           central mass. A measured value below the dashed line at zero points
           away from the IMBH.}
  \label{fig:accel_proj}
\end{figure}

\paragraph{Accelerations.}
None of the measured accelerations is significant: the vector magnitudes are
detected at only $0.4$--$2.3\sigma$, and the uncertainty ellipses in the right
panel of Figure~\ref{fig:imbh_position} reach back to the origin of each
vector. Leaving them out of the fit lowers the median mass by $4\%$ and the
$99\%$ lower limit by less than $1\%$, and moves the median IMBH position by $0.18''$. The fit
without them also provides an out-of-sample check: a bound orbit requires each
acceleration to point toward the IMBH, and none of the measured ones points
away by more than $1.2\sigma$ (Figure~\ref{fig:accel_proj}).

\paragraph{Including stars B and G.}
Adding the two fast-moving stars that \citetalias{Haberle2024} set aside
(Section~\ref{sec:intro}) has little effect on the results. With both added,
$M_\bullet = 4.4^{+0.9}_{-0.6}\times10^4\,\Msun$ and the $99\%$ lower limit
is $3.3\times10^4\,\Msun$; adding B or G alone gives medians of $4.2$ and
$4.6\times10^4\,\Msun$ and lower limits of $3.1$ and $3.3\times10^4\,\Msun$
(Figure~\ref{fig:variants} and Table~\ref{tab:system}). In these three fits, the median IMBH position moves by at most $0.12''$ from the baseline. Both
stars are therefore consistent with orbits around the same IMBH, but because
their astrometry is less reliable, we keep the five-star sample of \citetalias{Haberle2024} for the baseline fit.

\paragraph{Priors on the orbits.}
In the baseline fit, the prior on the orbits describes an isotropic population with a density
profile $\rho \propto r^{-3/2}$ (Section~\ref{sec:model_priors}). Using the
generalizations of Appendix~\ref{app:prior}, we varied the density slope
between $\rho \propto r^{-1}$ and the single-mass cusp $\rho \propto r^{-7/4}$ of
\citet{BahcallWolf1976}, the velocity anisotropy by a moderate amount in either direction,
$\beta \approx -0.3$ (tangential) and $+0.3$ (radial) at the radii of the
stars, and the upper period
bound by a factor of two in either direction. These change the $99\%$ lower
limit on the mass by at most $4\%$ (between $3.1$ and $3.3\times10^4\,\Msun$)
and the median mass by at most $7\%$ (between $4.2$ and $4.7\times10^4\,\Msun$). A steeper
cusp or more tangential orbits give slightly higher masses, and more radial
orbits slightly lower ones. The Bayesian evidences of these variations differ
by less than 1 in $\ln Z$, so the data do not distinguish between them.
Allowing all bound orbits ($e < 1$ instead of $e < 0.99$) has no significant
effect on the results.
Replacing the log-uniform mass prior with a uniform one raises the median by
$5\%$ and the lower limit by $2\%$.

\subsection{Tests on mock data}
\label{sec:mocks}

\begin{figure}[!tbp]
  \centering
  \includegraphics[width=\columnwidth]{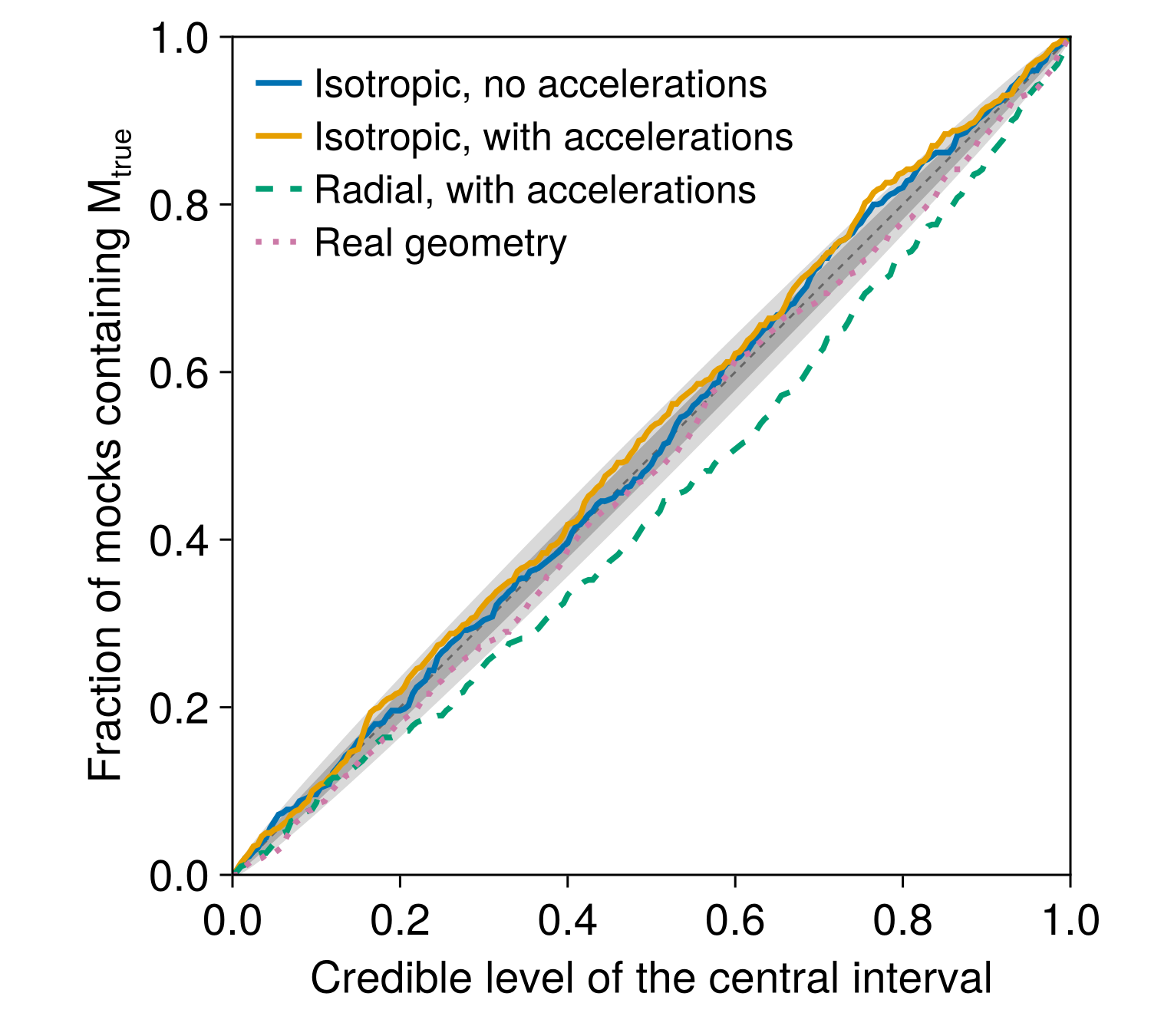}
  \caption{Coverage of the mass credible intervals on mock data: the fraction
  of mocks whose true mass lies within the central credible interval, as a
  function of the credible level. The curves are for 500 mocks drawn from an
  isotropic population, analyzed without and with the
  accelerations; 500 mocks drawn from a radially anisotropic population
  ($\beta \approx +0.3$), analyzed with the accelerations; and 500 mocks with
  the geometry of the real stars, analyzed with the accelerations.
  All mocks are fitted with the isotropic prior of the baseline fit.
  The dashed line marks equal fraction and credible level, and the gray bands the
  $\pm1\sigma$ and $\pm2\sigma$ binomial scatter for 500 mocks.}
  \label{fig:mocks}
\end{figure}

We tested our method on mock data sets built like the real one. For each
mock, we drew the IMBH mass, parallax, and position from the posterior of the
baseline fit, drew stars from the population of Section~\ref{sec:model_priors}
around this IMBH until five passed the selection of the real sample (faster
than $62\,\mathrm{km\,s^{-1}}$ on the sky), and gave them the measurement
uncertainties of the real stars A, C, D, E, and F, in random order, with LOS
velocities for the two labeled E and F. As in the real data, we kept only data
sets in which no acceleration exceeds $3\sigma$ ($28\%$ of them). Each mock
was then analyzed exactly as the real data, with and without the
accelerations. Figure~\ref{fig:mocks} shows the fraction of mocks whose true
mass falls within the central credible interval, as a function of the
credible level.

\paragraph{Isotropic mocks.}
For 500 mocks drawn from the same population as the prior, the $68\%$ and
$95\%$ intervals contain the true mass in $70$--$71\%$ and $96\%$ of the mocks,
with or without the accelerations, and the true mass lies above the $99\%$
lower limit in more than $99\%$. The posterior median is unbiased, with a mean
$\ln(M_\mathrm{median}/M_\mathrm{true})$ of $-0.010 \pm 0.009$ without the
accelerations and $+0.002 \pm 0.008$ with them, and a scatter of $18$--$20\%$
about the true mass. The true masses fall slightly more often in the lower
part of their posteriors than in the upper part ($18\%$ below the 16th
percentile and $11\%$ above the 84th, with the accelerations), mostly because
they are drawn from the posterior of the real data whereas the fits use much
broader priors.
For the IMBH position, the difference between the recovered and true offsets,
in units of the posterior uncertainty, has an rms of $0.87$--$1.02$, close to
the value of 1 expected if the position uncertainties are correctly sized.

\paragraph{Radially anisotropic mocks.}
For 500 mocks drawn from a radially anisotropic population ($\beta \approx
+0.3$ at the radii of the stars) but fitted with the isotropic prior of the
baseline fit, the median mass is $6$--$7\%$ too high, which matches the shift
of the real-data result when the prior is changed in the same way
(Section~\ref{sec:priors}). The whole posterior is shifted upward: the $68\%$
and $95\%$ intervals contain the true mass in $59\%$ and $93\%$ of the mocks,
and the true mass lies below the $99\%$ lower limit in $4\%$ of them instead
of $1\%$, but by at most $7\%$. Since fitting the real data with the radial
prior lowers the limit by $4\%$ (Section~\ref{sec:priors}), the lower limit
holds to within a few percent when the assumed population differs from the
true one, which for the real stars is unknown.

\paragraph{Mocks of the real geometry.}
We analyzed 500 mocks that reproduce the geometry of the real stars: the
IMBH and the five stars were taken from the same posterior draw of the
baseline fit, and only the measurement noise is new. The $68\%$ and $95\%$
intervals contain the true mass in $68\%$ and $93\%$ of them, and the true
mass lies above the $99\%$ lower limit in $98\%$. If we shift the percentiles
we quote for the real data so that, in these mocks, they would have bracketed
the true mass at the intended rates, the median rises by $3\%$; the same
correction from the isotropic mocks lowers it by $2\%$. Both changes are well within the uncertainties of the
baseline fit. Adding LOS velocities with $5\,\mathrm{km\,s^{-1}}$
uncertainties for stars A, C, and D, the precision expected from GO-5137
(Section~\ref{sec:orbits}), leaves the $99\%$ lower limit of these mocks
unchanged on average, because the velocities do not constrain the LOS
distances of the stars. Only if star A moves faster than about
$50\,\mathrm{km\,s^{-1}}$ along the line of sight, which our posterior gives
an $18\%$ chance, does its LOS velocity raise the lower limit, by
$5$--$10\%$.

\paragraph{Role of the selection conditioning.}
The upper side of the posterior is set mostly by the selection conditioning
(Equation~\ref{eq:selection}): a more massive IMBH would typically give the
selected stars higher speeds than those observed. Without the conditioning,
the median mass recovered from the isotropic mocks is $29\%$ too high on
average, and the true mass falls below the $99\%$ lower limit in $7\%$ of
the mocks instead of $1\%$. The conditioning is
therefore needed when the stars are drawn from the assumed population
(Section~\ref{sec:disc_mass}).

\paragraph{Orbital elements.}
In the isotropic mocks, the $68\%$ intervals of the orbital elements and of
the LOS distance and velocity contain the true value in $67$--$74\%$ of cases
for each star, and their medians lie within $8\%$ of the truth, or within
$0.02$ in $e$ and $1.3^\circ$ in $i$. In the 500 mocks of the real geometry,
$e$ and $i$ are recovered as well. The median semi-major axes and periods of
stars A and E are $0.6$--$0.8$ times the true values, but their $68\%$
intervals still contain the true value in $66$--$71\%$ of the mocks: these
two stars move close to the local escape speed, so their semi-major axes and
periods are poorly constrained and shift strongly with small changes in the
mass and 3D distance.

\section{Discussion}
\label{sec:discussion}

\subsection{IMBH mass}
\label{sec:disc_mass}

Modeling the five fast-moving stars as being on bound Keplerian orbits around
a single IMBH, with priors that describe an isotropic population and are
conditioned on the selection of the stars by their speed on the sky, we find
$M_\bullet = 4.5^{+1.2}_{-0.7}\times10^4\,\Msun$. The most robust result is
the lower limit, $M_\bullet > 3.2\times10^4\,\Msun$ at $99\%$ credibility,
which changes by at most $4\%$ across the priors we tested and remains at
$2.8\times10^4\,\Msun$ or above when any one star is left out
(Section~\ref{sec:priors}). The median is our best estimate assuming the stars
are among the fastest members of a population orbiting the IMBH: it changes
by at most $7\%$ across the
population models we tested (Section~\ref{sec:priors}), and it is unbiased in
tests on mocks drawn from such a population (Section~\ref{sec:mocks}). The
upper side of the posterior rests on this assumption, through the
conditioning on the selection of the stars: without it, the median would be
$6.2\times10^4\,\Msun$, while the $99\%$ lower limit would change only from
$3.2$ to $3.5\times10^4\,\Msun$, but the mass would then be overestimated in
the same mocks (Section~\ref{sec:mocks}). The upper bound of the mass prior,
at $10^5\,\Msun$, trims only the far upper tail
(Section~\ref{sec:model_priors}).

\paragraph{Comparison with $N$-body models.}
The $N$-body models that \citetalias{Haberle2024} compared with the central
velocity distribution provide a separate check on our inferred mass. Of the IMBH masses in
their grid, those of $39{,}000$ and $47{,}000\,\Msun$ best match the observed
fraction of fast-moving stars and their velocity distribution, respectively,
whereas the next model, at $78{,}000\,\Msun$, overpredicts the number of
fast-moving stars. Our posterior median, $4.5\times10^4\,\Msun$, lies between
the two best-matching models, and our $68\%$ interval
($3.7$--$5.7\times10^4\,\Msun$) spans both, while $2\%$
of the posterior lies above $8\times10^4\,\Msun$, near the disfavored model.
\citetalias{Haberle2024} also caution that the comparison is limited by
small-number statistics.

\paragraph{Lower limit.}
The stars that matter most for the lower limit are not the fastest but those
farthest from the IMBH. A star bound to it satisfies $v^2 < 2GM_\bullet/r$, where $r$ is its
separation from the black hole, and since the unknown LOS
terms can only increase both the velocity and the separation
($v \ge v_{2D}$ and $r \ge r_\perp$, with $r_\perp$ the separation projected
on the sky from the inferred IMBH position), boundedness alone requires
\begin{equation}
  M_\bullet > \frac{v_{2D}^2\,r_\perp}{2G}.
  \label{eq:mass_floor}
\end{equation}
Because the requirement scales as $v_{2D}^2\,r_\perp$, and the projected
separations from our inferred center span a factor of $4.9$ across the sample
against a factor of
$2.8$ in the measured $v_{2D}^2$, the outer stars E and F carry more weight than their
velocities alone would suggest. This runs contrary to intuition: star A is
the fastest of the five at $113$~km\,s$^{-1}$, but at its inferred projected
separation it requires only $M_\bullet > 2.3\times10^4\,\Msun$, whereas star
F, the slowest at $67$~km\,s$^{-1}$, requires
$3.0\times10^4\,\Msun$.

Equation~\ref{eq:mass_floor} contains no orbital element. Its only model
inputs are the center from which $r_\perp$ is measured and the adopted
distance, which enters as $d^3$ since both $v_{2D}$ and $r_\perp$ scale with
it. The dependence on the center is modest: at the five leave-one-out
centers, star F's mass floor changes by up to $15\%$ in either direction. The distance matters
even less: the $0.9\%$ parallax uncertainty
propagates to under $3\%$ in the mass floor. Note that taken individually, a single
star admits an arbitrarily small mass, since the black hole could in
principle coincide with it \citepalias{Haberle2024}. It is the joint
requirement that all five be bound to the same center that localizes the IMBH
and makes the limit meaningful.

Our $99\%$ lower limit on $M_\bullet$ is a factor of $1.5$ higher than that
of \citetalias{Haberle2024}, and this difference comes from how each analysis
defines a bound star. \citetalias{Haberle2024}
add the central escape velocity of the cluster itself,
$v_\mathrm{esc,cl} = 62$~km\,s$^{-1}$, in quadrature to that of the black
hole, so that the IMBH only has to supply the excess: their condition is
$M_\bullet > (v_{2D}^2 - v_\mathrm{esc,cl}^2)\,r_\perp/2G$, the mass needed to
keep the stars from escaping the cluster. Minimized over the black hole
position it gives their lower limit of $8{,}200\,\Msun$, and it is also the
boundedness term of their MCMC analysis, which adds the acceleration
measurements, marginalizes over the black hole position and the five
line-of-sight distances, and gives $M_\bullet > 21{,}100\,\Msun$ at $99\%$
confidence. Our Keplerian model contains no cluster potential, and therefore
requires each star to be bound to the IMBH alone
(Equation~\ref{eq:mass_floor}). For the orbits themselves this is a good
approximation: the small region occupied by the fast-moving stars encloses
a negligible fraction of the cluster mass, so the potential of the cluster
itself (excluding the IMBH) can be taken as constant within it, as
\citetalias{Haberle2024} also assume, and a
constant potential decides whether a star can leave the cluster, not how it
moves about the black hole.

The two conditions differ most for the slowest stars. Only $21\%$ and $15\%$
of $v_{2D}^2$ exceeds the cluster term for stars E and F, so they contribute
almost nothing to the limit of \citetalias{Haberle2024}, which is set by
star~A, whereas under Equation~\ref{eq:mass_floor} they are the most
demanding. Evaluated at our inferred center, the condition of
\citetalias{Haberle2024} requires $M_\bullet > 1.6\times10^4\,\Msun$, set by
star A, against $3.0\times10^4\,\Msun$, set by star F, for
Equation~\ref{eq:mass_floor}; at their MCMC center, which lies $0.6''$ from
ours and is consistent with it within the uncertainties
(Table~\ref{tab:centers}), the two give $2.8$ and $4.0\times10^4\,\Msun$. At
either center the choice of condition changes the limit by a factor of
$1.4$--$1.9$, which accounts for the difference between the published
limits.

The limit of \citetalias{Haberle2024} is thus the more conservative of the
two, and ours is conditional on the stars orbiting the IMBH itself. We regard
the latter as the natural premise for an orbit fit, but it is an assumption.
Stars this far inside the sphere of influence are expected to be
predominantly bound to the IMBH, because the density of bound stars rises
more steeply toward it than that of cluster stars passing through the
central region \citep{BahcallWolf1976}, so most, though not necessarily all, of the five
should be bound to the IMBH. A passing star cannot be excluded for any
individual object with the present data. Testing this requires both the 3D
speed of the star and its 3D distance from the IMBH: a LOS velocity would give the
first, and a significant acceleration the second
(Section~\ref{sec:forecast}). A LOS velocity alone can reveal a star to be unbound
only if its 3D speed exceeds the escape speed at its projected distance. The
condition of \citetalias{Haberle2024} is also the extreme case: it lets each
star fall in from the outskirts of the cluster and arrive near the IMBH
already moving at the cluster escape speed, so that the IMBH has to account only for the rest of its observed speed. If the
stars instead came in at a speed of order the central velocity dispersion
($\approx\!20$~km\,s$^{-1}$; Section~\ref{sec:orbit_model}), the mass floor
at our center would fall only from $3.0$ to $2.8\times10^4\,\Msun$. Leaving
out any one star keeps our $99\%$ lower limit at $2.8\times10^4\,\Msun$ or
above (Section~\ref{sec:priors}), so it does not rest on any single star being
bound to the IMBH.
A more complete
treatment would marginalize over
whether each star is bound to the IMBH, with a prior set by the expected fraction of
passing stars, but we leave this to future work.

\paragraph{Black hole scaling relations and growth.}
\omegacen is widely regarded as the stripped nucleus of an accreted dwarf
galaxy \citep[e.g.][]{Bekki2003}, and its IMBH can therefore be placed on the
black hole scaling relations alongside other such systems.
\citet{Limberg2024} does this using the $M_\bullet$--$\sigma_\star$ relation
of \citet{Greene2020}, which, unlike relations calibrated on massive
ellipticals, is fitted so as to extend into the dwarf and IMBH regime. They
find that \omegacen\ lies on the relation for the lower limits of
\citetalias{Haberle2024}, as do other stripped nuclei and
ultracompact dwarf galaxies with detected central black holes. Taking a
stellar velocity dispersion of $\sigma_\star = 22.6\,\mathrm{km\,s^{-1}}$ for
\omegacen \citep{Pechetti2024}, the relation predicts $1.0\times10^4\,\Msun$ for the
all-galaxy sample and $2.4\times10^4\,\Msun$ for late-type hosts.
\citet{Limberg2024} argues for the latter comparison, since the progenitor of
\omegacen\ is most plausibly the \textit{Gaia}-Sausage/Enceladus (GSE) dwarf
\citep{Massari2019, Callingham2022}, whose analogues in cosmological
simulations are star-forming systems. Our inferred mass lies $0.3$~dex above the
late-type relation, about half its $0.58$~dex intrinsic scatter. Against the
all-galaxy relation the offset is larger, $0.7$~dex or $1.2$ times its
$0.55$~dex scatter, but still short of a significant discrepancy. The same
holds for our lower limit, which exceeds the two predictions by $0.1$ and
$0.5$~dex: the
relation sits below our lower limit, but by no more than its scatter. On either comparison, the central mass we infer is not unusual for a
system of this kind.

\citet{Motta2026} simulate GSE-like dwarf galaxies
merging with a Milky Way-like host and find that the interaction increases the
mass of the dwarf's central black hole through gas accretion by about two
orders of magnitude, and
estimate that a stellar-mass seed of $100\,\Msun$ would grow to about
$1$--$3\times10^4\,\Msun$. Our lower limit lies at the upper end of this range
and our median above it, so if \omegacen\ is the nucleus of GSE, its IMBH may
have started from a heavier seed or grown more than in these simulations. A heavier seed could come from star clusters that sink
to the nucleus by dynamical friction: in the models of \citet{Torniamenti2026},
black hole mergers in such clusters produce black holes of up to
$\sim\!300\,\Msun$ for typical cluster sizes, but could seed galactic nuclei with
IMBHs above $10^4\,\Msun$ if the clusters are born more compact, with radii
$\lesssim 0.5$~pc.
More growth is found by \citet{GonzalezPrieto2025}, whose
Monte Carlo $N$-body simulations of \omegacen\ include detailed loss-cone
dynamics for stars, binaries, and compact objects. Their seeds of
$500$--$5{,}000\,\Msun$ grow, mostly by capturing compact objects, to IMBHs of
around $50{,}000\,\Msun$ over 12 Gyr, close to our median, while reproducing the observed surface brightness and
velocity dispersion profiles of the cluster. In their models, the fast-moving
stars within the inner $0.2''$ come mainly from binary disruptions by the IMBH,
on orbits so tight that most are tidally disrupted within a few million years.

\subsection{IMBH position}
\label{sec:discussion_position}

Our inferred IMBH position lies $0.45''$ almost due north of the
\citetalias{Anderson2010} star-count center, consistent with it within
$1.2\sigma$ (Section~\ref{sec:mass_position}). The MCMC position of
\citetalias{Haberle2024} lies $0.77''$ northeast of that center and $0.60''$
east of ours (Table~\ref{tab:centers}). The two are consistent within their
uncertainties, even though they rest on largely different information:
theirs is dominated by the marginal acceleration signal of star~D, and ours
by the requirement that five Keplerian orbits share a focus, the
accelerations moving it by only $0.18''$ (Section~\ref{sec:priors}).
Neither analysis establishes a significant displacement from the star-count
center.

A black hole in a dense stellar system does not necessarily sit exactly at the density
center, but executes a Brownian random walk driven by gravitational encounters
with the surrounding stars. For a black hole in energy equipartition with
those stars, $M_\bullet \langle v_\bullet^2\rangle \approx m_\star \sigma^2$,
moving in the harmonic potential of a core of roughly constant density, the
wandering amplitude is of order \citep{BahcallWolf1976, Chatterjee2002}
\begin{equation}
  r_\mathrm{w} \sim r_\mathrm{c} \sqrt{\frac{m_\star}{M_\bullet}},
  \label{eq:wander}
\end{equation}
where $r_\mathrm{c}$ is the core radius and $m_\star$ the mass of the stars
that exchange energy with the black hole. For \omegacen, with
$r_\mathrm{c} \approx 4.3$~pc\footnote{From the globular cluster database
of H.\ Baumgardt,
\url{https://people.smp.uq.edu.au/HolgerBaumgardt/globular/parameter.html};
see \citet{Baumgardt2018}.},
$m_\star \approx 1\,\Msun$ and $M_\bullet \approx
4.5\times10^4\,\Msun$, this gives $r_\mathrm{w} \sim 0.02$~pc,
or $\approx 0.77''$; a heavier effective mass for the stars and
remnants in a mass-segregated core would increase this by a factor of a few.
The corresponding velocity, $v_\bullet \sim \sigma\sqrt{m_\star/M_\bullet}
\approx 0.09\,\mathrm{km\,s^{-1}}$, is three orders of magnitude below the
measured 2D velocities of the fast-moving stars. The motion of the IMBH
relative to the cluster frame in which those velocities are measured is
therefore negligible, which justifies treating it as fixed in our model.

Our inferred offset of $0.45''$ is smaller than this wandering amplitude, but
the comparison does not test the wandering: the star-count center from which
the offset is measured is itself uncertain by $\sim\!1''$ in each coordinate
(Table~\ref{tab:centers}), more than both the offset and the wandering
amplitude. An IMBH at rest at the cluster center and one wandering by the
amount estimated from Equation~\ref{eq:wander} are therefore equally
consistent with our position. The same estimate sets a scale beyond which an offset would be
difficult to explain. A displacement of more than a few arcseconds would
require either a much lower black hole mass or a mechanism other than
Brownian motion, such as a recoil from a merger or a recent strong encounter.

\subsection{Forecast for significant detection of accelerations}
\label{sec:forecast}

\begin{figure}[!tbp]
    \centering
    \includegraphics[width=\columnwidth]{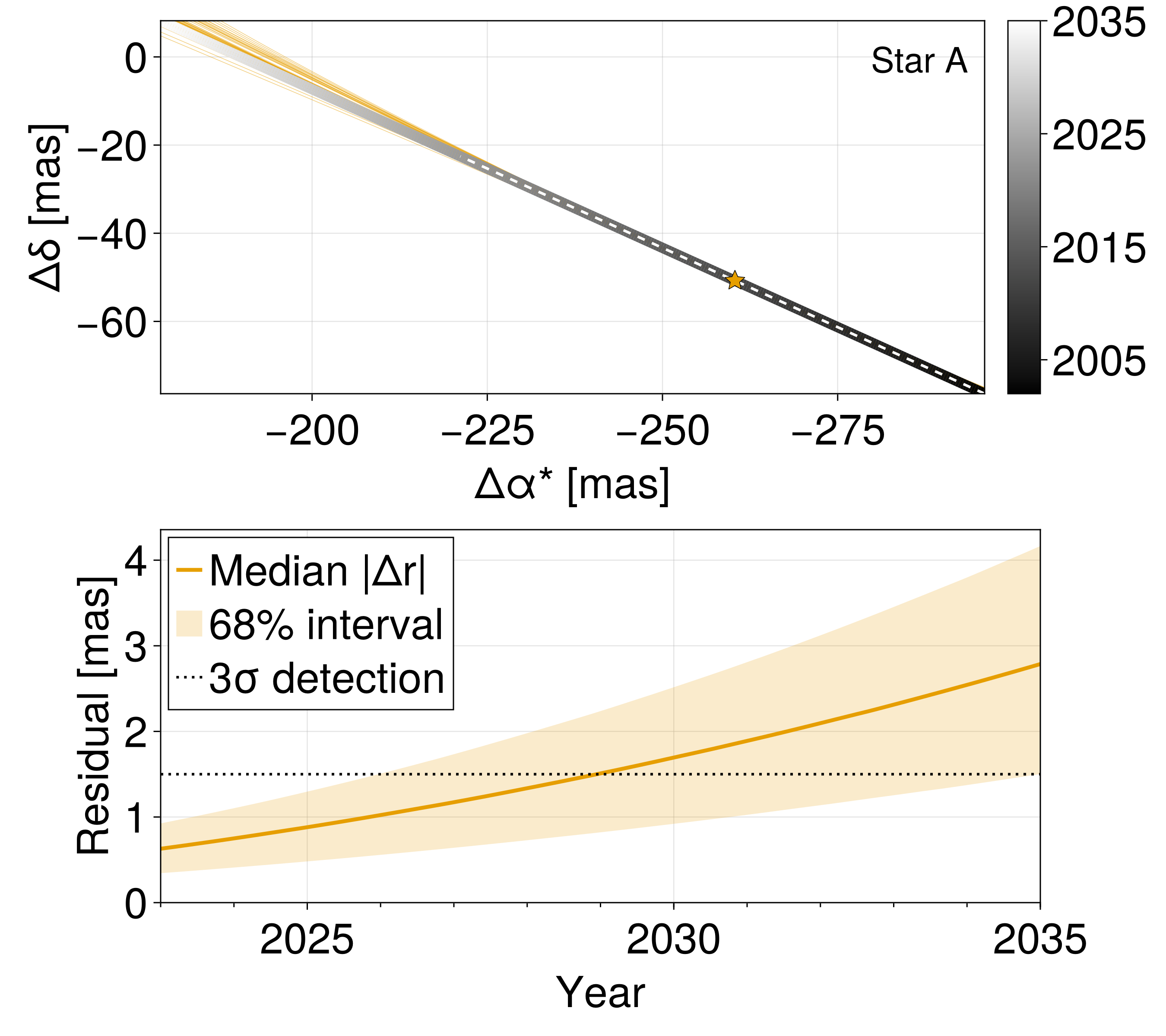}
    \caption{Forecast deviation from linear proper motion for star A, the
    star with the best prospect of a detection.
    The top panel shows 50 orbits from
    the posterior draws of the baseline fit (thin orange curves) and the linear extrapolation
    of the measured proper motion (gray band, shaded by year from 2002 to
    2035 as given by the color bar). The dashed white line marks the part of
    that extrapolation covered by the
    observed \HST baseline (2002--2023). The star symbol marks the observed sky
    position at the reference epoch. The bottom panel shows the positional
    residual $|\Delta r|$ between each posterior orbit and the linear
    extrapolation of its own position and proper motion at the reference
    epoch, as a function of forecast year. The solid line is the
    median, and the shaded band indicates the $68\%$ credible interval. The
    dotted horizontal line marks the $3\sigma$
    detection threshold of $1.5$~mas.}
    \label{fig:curvature_A}
\end{figure}

\begin{figure}[!tbp]
    \centering
    \includegraphics[width=\linewidth]{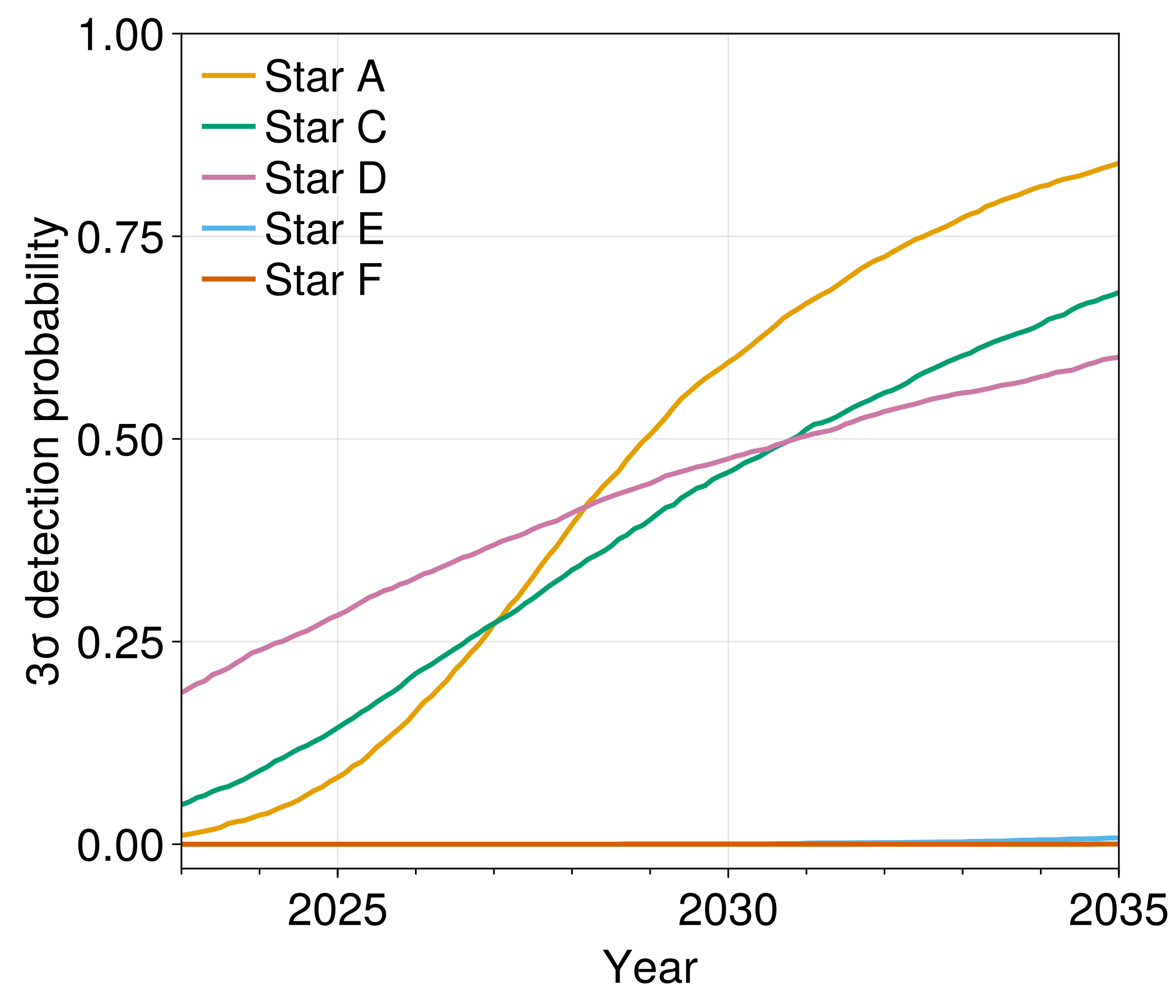}
    \caption{Fraction of posterior draws with position residual
    $|\Delta r|$ exceeding the $3\sigma$ detection threshold, as a function of
    year, for each of the five fast-moving stars.}
    \label{fig:curvature_fractions}
\end{figure}

As a simple estimate of when future astrometry could detect the sky-plane
accelerations of the fast-moving stars, we compute how far each posterior orbit departs from
linear motion. For each star and each of the $4000$ posterior draws, we
extrapolate linearly the position and proper motion of the orbit at the
reference epoch $t_0$, and record the positional residual $|\Delta r|$
between the orbit and that line at epochs from 2023 to 2035. This
residual is the astrometric curvature produced by the sky-plane acceleration
$\dot{\boldsymbol{\mu}}$ of the star at $t_0$: to leading order,
$|\Delta r| \approx \frac{1}{2} |\dot{\boldsymbol{\mu}}|\, \Delta t^2$, with $\Delta t$
the time elapsed since $t_0$. We adopt a $3\sigma$ detection threshold of $1.5$~mas,
for an assumed single-epoch positional uncertainty of $\sigma = 0.5$~mas, and
take the fraction of samples exceeding it as the probability of resolving the
acceleration. This is about the level at which \HST\ positions extrapolated
with their proper motions agree with JWST positions after 13 years
($0.48$~mas per coordinate for bright stars), while the single-image precision
of NIRCam at the magnitudes of stars A, C, and D ($m_\mathrm{F606W} =
23.4$--$24.1$; \citetalias{Haberle2024}) is about $0.3$--$0.4$~mas, and about
$0.2$~mas for the brighter stars E and F \citep{Haberle2026}.
This is obviously a simplified forecast. It treats the position and proper motion at
$t_0$ as exactly known and compares the orbit with that line at a single
future epoch, whereas a real measurement would fit the position, proper
motion, and acceleration jointly to all epochs.

Figure~\ref{fig:curvature_A} shows the forecast for star A. Its median
residual is $1.3\sigma$ at the end of the \HST baseline (2023) and grows to
$3.4\sigma$ by 2030, while the fraction of draws above the $3\sigma$
threshold rises from $1\%$ to $60\%$ over the same interval, and to $84\%$
by 2035 (Figure~\ref{fig:curvature_fractions}). Stars C and D have similar
prospects by 2030 ($46\%$ and $48\%$), rising more slowly afterward ($68\%$
and $60\%$ by 2035), while for stars E and F the probability remains below
$1\%$ through 2035. The differences between stars reflect their sky-plane
accelerations, which scale as $M_\bullet\,r_\perp/r_\mathrm{3D}^3$: stars A,
C, and D lie about $5\times10^3$~AU from the IMBH, whereas E and F, at
$1.1$--$1.4\times10^4$~AU (Table~\ref{tab:orbits}), are too distant to show
measurable curvature on this timescale: their median residuals by 2035,
$0.5$ and $0.4$~mas, are comparable to the agreement between \HST\ and JWST
positions, so even the higher precision of JWST would not make them detectable.
With the same positional uncertainty assumed for every star, continued
astrometry gives each of stars A, C, and D a roughly even chance of a
$3\sigma$ detection by 2030. However, the astrometry of stars C and D is less
precise than that of star A (their \HST\ proper-motion and acceleration
uncertainties in right ascension are two to four times larger;
\citetalias{Haberle2024}), so their prospects are likely overstated here.

A detection of accelerations would also require controlling any systematic
offset common to the measured accelerations of the stars. The present
acceleration residuals may point to such an offset, although the evidence for
it is not conclusive: in right ascension, the measured accelerations of stars
D, E, and F lie about $2\sigma$ above the predictions of the baseline fit and
that of star A $1.4\sigma$ below (Figure~\ref{fig:residuals}). An error in the IMBH
mass or position would not shift the accelerations of all stars in the same direction, but a
residual acceleration of the reference frame could.

A significant acceleration
measurement would help tighten the constraints on the IMBH mass and position
and test whether each star is bound to the IMBH
(Section~\ref{sec:disc_mass}). The JWST program GO-8322 (PI: M. H\"aberle), which monitors the
fast-moving stars with epochs in 2025, 2027, and 2028 and is expected to
measure their accelerations with uncertainties 2.5 times smaller than \HST\
\citep{Haberle2026}, will test these predictions. With the uncertainties of
\citetalias{Haberle2024} reduced by this factor, our posterior predicts a
$3\sigma$ detection of the acceleration of star A with a probability of
$43\%$, of star D with $25\%$, and of star C with $7\%$, and below $1\%$ for
stars E and F. For star A, this is close to the curvature forecast above,
which gives $39\%$ by 2028, the last epoch of the program; for stars C and D
the curvature forecast gives $34\%$ and $41\%$, higher because it assumes the
same positional precision for every star. At this precision, an offset of the size the present acceleration residuals may point to would itself appear at about $2\sigma$ in star A
and $4\sigma$ in stars E and F, whose predicted accelerations are small
(medians of $0.0020$ and $0.0014\,\mathrm{mas\,yr^{-2}}$), so that stars E and F could be used
to calibrate it.

\section{Conclusions}
\label{sec:conclusions}

We have modeled the five fast-moving stars (A, C, D, E, F) around the IMBH
candidate in the globular cluster \omegacen as being on bound Keplerian orbits
around a single IMBH, fitting for its mass and sky position and marginalizing
over the unmeasured LOS distances and velocities of the stars. The priors
describe an isotropic, steady population of stars around the IMBH and are
conditioned on the selection of the stars as fast-moving. Our main
conclusions are the following:

\begin{enumerate}

\item \textbf{IMBH mass.} Assuming these stars are among the fastest members
  of a population orbiting the IMBH, our best estimate is
  $M_\bullet = 4.5^{+1.2}_{-0.7}\times10^4\,\Msun$. This assumption sets the
  upper side of the posterior, but the median changes by at most $7\%$ across
  a range of plausible population models. The most robust result
  is the lower limit, $M_\bullet > 3.2\times10^4\,\Msun$ at $99\%$
  credibility, which does not rely on this assumption, changes by at most
  $4\%$ across the priors we tested,
  remains at $2.8\times10^4\,\Msun$ or above when any single star is excluded, and
  holds in tests on mock data, to within a few percent when the assumed
  population differs from the true one (Section~\ref{sec:mocks}). It is $1.5$ times
  the $99\%$ lower limit of \citetalias{Haberle2024}, because their limit
  requires only that the stars not escape the cluster, whereas ours requires
  them to be bound to the IMBH itself (Section~\ref{sec:disc_mass}). Our
  median lies between the $N$-body models with IMBHs of $39{,}000$ and $47{,}000\,\Msun$
  favored by \citetalias{Haberle2024}.

\item \textbf{IMBH position.} We infer that the IMBH lies at
  $(\Delta\alpha^*_0,\,\Delta\delta_0) =
  (+0.05^{+0.27}_{-0.44},\, +0.44^{+0.26}_{-0.36})''$ from the
  \citetalias{Anderson2010} star-count center, consistent with it within
  $1.2\sigma$, and $0.60''$ from the MCMC position of
  \citetalias{Haberle2024} (Table~\ref{tab:centers}). It moves by at most
  $0.34''$ across the variations we tested, within its uncertainties. It is
  consistent with no offset. The Brownian wandering expected for a black hole
  of this mass ($\sim\!0.8''$) is smaller than the $\sim\!1''$ uncertainty of
  the star-count center, so our position cannot yet test it.

\item \textbf{Forecast for measurable accelerations.} Our estimated probability of a
  $3\sigma$ detection of the orbital curvature is about $60\%$ for star A by
  2030 and $84\%$ by 2035. For stars C and D it is lower ($46$--$48\%$ by
  2030), and likely overstated, since their astrometry is less precise, and it
  remains below $1\%$ for E and F (Section~\ref{sec:forecast}). With the precision expected from the JWST
  program GO-8322, we estimate that the acceleration of star A has a $43\%$
  chance of a $3\sigma$ detection by the end of the program in 2028
  (Section~\ref{sec:forecast}).

\item \textbf{Predicted line-of-sight velocities.} For the three stars
  without a published LOS velocity yet, the model predicts speeds of
  $|v_\mathrm{LOS}| = 24^{+27}_{-17}$, $32^{+35}_{-23}$, and
  $42^{+45}_{-29}$~km\,s$^{-1}$ for stars A, C, and D
  (Table~\ref{tab:orbits}), with either sign equally likely
  (Section~\ref{sec:orbits}). These predictions will be tested by the JWST
  NIRSpec program GO-5137 (K. Goold et al., in preparation). Each observable enters as a separate likelihood term, so
  such measurements, and improved accelerations, can easily be incorporated
  into our framework. Since the mass and the orbits also depend on the
  unknown LOS distances of the stars, improved accelerations, which constrain
  these distances, will likely be needed to sharpen the inference further.

\end{enumerate}

Finally, our Keplerian model neglects the gravitational potential of the
cluster's extended mass, a good approximation at the present distances of
the fast-moving stars from the IMBH (Section~\ref{sec:orbit_model}). We
leave models that include it explicitly to future work.
As with the S-stars at the Galactic center, the orbits of the fast-moving
stars in \omegacen will be better constrained as the astrometric baseline
grows and, if the IMBH is confirmed, its properties will come into focus
with them.

\section*{Data availability}
All measurements used in this work are published in \citetalias{Haberle2024}
and \citet{Nitschai2023}, and are compiled in Table~\ref{tab:stardata}. The
posteriors of the fits listed in Table~\ref{tab:system} are available from
the corresponding authors on reasonable request.

\begin{acknowledgments}
This work was conducted at Saint Mary’s University in Halifax, which is
located in Mi’kma’ki, the ancestral and unceded territory of the Mi’kmaq
People. We acknowledge our responsibility to recognize this truth, and to
respect and honour the land, its peoples, and the cultures that have cared for
it for countless generations.

VHB acknowledges the support of the Natural Sciences and Engineering Research
Council of Canada (NSERC) through grant RGPIN-2020-05990. MH acknowledges
support from the Dean of Science at Saint Mary's University through a Dr. John
C. O’C. Young - Dean of Science Summer Research Award, and from an NSERC USRA
award. This research was enabled in part by support provided by ACENET
(ace-net.ca) and the Digital Research Alliance of Canada (alliance.can.ca).
VHB thanks Mark Gieles, Nolan Dickson, Maximilian Häberle, Peter Smith, Nadine Neumayer, and Anil Seth
  for
interesting discussions.

\end{acknowledgments}

\software{Julia \citep{Julia2017}, \octofitter \citep{Thompson2023a},
Pigeons.jl \citep{surjanovic2025}, Distributions.jl \citep{Distributions2021}, Makie.jl \citep{Makie2021},
PairPlots.jl \citep{PairPlots}, HCubature.jl
(\url{https://github.com/JuliaMath/HCubature.jl}).}

\appendix
\restartappendixnumbering

\section{Fast-moving stars data}
\label{app:stardata}

Table~\ref{tab:stardata} lists the measurements of the seven fast-moving stars
of \citetalias{Haberle2024} used in this work.

\begin{table*}[!tbp]
  \centering
  \caption{Observational data for the seven fast-moving stars of
           \citetalias{Haberle2024}, at the reference epoch $t_0 = 2012.0$
           (Section~\ref{sec:likelihood}). The baseline fit uses the five most
           reliably measured stars (A, C, D, E, F); stars B and G are excluded
           from it and used only in the variations of
           Section~\ref{sec:priors}. Rows give the
           sky position offsets $(\Delta\alpha^*, \Delta\delta)$ (computed from
           the coordinates in Extended Data Table~1a of \citetalias{Haberle2024})
           and the projected distance $r_\mathrm{proj}$ (from the same table)
           relative to the
           \citetalias{Anderson2010} cluster center, the proper-motion
           components $(\mu_{\alpha^*}, \mu_\delta)$, the proper-motion
           accelerations $(\dot\mu_{\alpha^*}, \dot\mu_\delta)$, the
           plane-of-sky velocity $v_{2D}$ (from Extended Data Table~1b of
           \citetalias{Haberle2024}), and the LOS velocity
           $v_\mathrm{LOS}$, with $1\sigma$ uncertainties for the kinematic
           quantities.
           The cluster systemic velocity
           ($232.78\pm0.21\,\mathrm{km\,s^{-1}}$; see
           Section~\ref{sec:likelihood}) has been
           subtracted from $v_\mathrm{LOS}$.}
  \label{tab:stardata}
  \begin{tabular}{lccccccc}
    \hline
     & A & B\tablenotemark{\dag} & C & D & E & F & G\tablenotemark{\dag} \\
    \hline
    \multicolumn{8}{l}{Position (arcsec)} \\
    $\Delta\alpha^*$ & $-0.260$ & $+0.135$ & $-0.476$ & $+0.003$ & $+1.155$ & $+2.139$ & $-1.702$ \\
    $\Delta\delta$   & $-0.051$ & $-0.520$ & $+0.728$ & $+0.886$ & $-0.666$ & $+1.105$ & $+1.839$ \\
    $r_\mathrm{proj}$ & $0.265$ & $0.537$ & $0.870$ & $0.886$ & $1.333$ & $2.408$ & $2.506$ \\
    \hline
    \multicolumn{8}{l}{Proper motion (mas\,yr$^{-1}$)} \\
    $\mu_{\alpha^*}$ & $3.563\pm0.038$ & $2.167\pm0.182$ & $1.117\pm0.127$ & $2.559\pm0.082$ & $-2.149\pm0.025$ & $0.436\pm0.017$ & $-1.317\pm0.098$ \\
    $\mu_\delta$     & $2.564\pm0.055$ & $1.415\pm0.081$ & $3.514\pm0.056$ & $-1.617\pm0.061$ & $1.638\pm0.037$ & $-2.584\pm0.016$ & $2.207\pm0.062$ \\
    \hline
    \multicolumn{8}{l}{Proper-motion acceleration ($10^{-3}$\,mas\,yr$^{-2}$)} \\
    $\dot\mu_{\alpha^*}$ & $-6.9\pm8.3$ & $+70.2\pm23.9$ & $+2.8\pm33.3$ & $+35.7\pm17.7$ & $+7.2\pm4.2$ & $+5.2\pm3.8$ & $-19.7\pm26.7$ \\
    $\dot\mu_\delta$     & $+8.5\pm9.8$ & $+22.8\pm15.7$ & $-6.0\pm12.3$ & $-19.4\pm16.2$ & $-0.9\pm7.5$ & $-1.5\pm3.8$ & $+17.3\pm17.0$ \\
    \hline
    \multicolumn{8}{l}{Velocity (km\,s$^{-1}$)} \\
    $v_{2D}$ & $113.0\pm1.1$ & $66.6\pm4.1$ & $94.9\pm1.7$ & $77.9\pm2.0$ & $69.6\pm0.8$ & $67.4\pm0.4$ & $66.2\pm1.9$ \\
    $v_\mathrm{LOS}$ & \ldots & \ldots & \ldots & \ldots & $+28.9\pm2.7$ & $-0.3\pm4.0$ & \ldots \\
    \hline
  \end{tabular}
  \tablenotetext{\dag}{Excluded by \citetalias{Haberle2024}: their velocities
  are not $3\sigma$ above the escape velocity, and both show comparatively
  poor point-spread-function fits.}
\end{table*}

\section{Prior in position and velocity}
\label{app:prior}

For a given IMBH mass, the six orbital elements of a star and its 6D
phase-space coordinates at $t_0$, the position $\mathbf{x}$ and velocity
$\mathbf{v}$, determine each other uniquely. To express the priors of Section~\ref{sec:model_priors} as a
density in $(\mathbf{x}, \mathbf{v})$, we use the Delaunay variables
\begin{equation}
  L = \sqrt{GM_\bullet a}, \quad G_\mathrm{D} = L\sqrt{1-e^2}, \quad
  H = G_\mathrm{D}\cos i, \quad \ell, \quad \omega, \quad \Omega,
\end{equation}
which are canonical, so that $\mathrm{d}^3x\,\mathrm{d}^3v =
\mathrm{d}L\,\mathrm{d}G_\mathrm{D}\,\mathrm{d}H\,\mathrm{d}\ell\,
\mathrm{d}\omega\,\mathrm{d}\Omega$ \citep[e.g.][]{BinneyTremaine2008}. With
$P = 2\pi L^3/(GM_\bullet)^2$, $e = (1 - G_\mathrm{D}^2/L^2)^{1/2}$, and
$\cos i = H/G_\mathrm{D}$, the Jacobian factors are
$\mathrm{d}P/\mathrm{d}L = 6\pi L^2/(GM_\bullet)^2$,
$|\partial e/\partial G_\mathrm{D}| = G_\mathrm{D}/(L^2 e)$, and
$\partial\cos i/\partial H = 1/G_\mathrm{D}$. For a period uniform over
an interval of width $\Delta P$, an eccentricity distribution $p(e)$,
$\cos i$ uniform on $[-1, 1]$, and $\ell$, $\omega$, $\Omega$ uniform on
$[0, 2\pi)$, the prior density per unit phase-space volume is therefore
\begin{equation}
  \pi(\mathbf{x}, \mathbf{v} \mid M_\bullet) =
  \frac{3\,p(e)}{8\pi^2\,\Delta P\,(GM_\bullet)^2\,e}.
  \label{eq:state_prior}
\end{equation}
For the thermal distribution, $p(e) \propto e$, this density is constant over
all bound orbits with $10 \le P \le 5\times10^5$\,yr and $e < 0.99$, and zero
elsewhere. A constant phase-space density of bound stars is an isotropic
population with a distribution function independent of energy. Its density
around a point mass scales as $\rho \propto r^{-3/2}$. A uniform period
distribution puts the same number of stars in every equal interval of period,
so that $\mathrm{d}N/\mathrm{d}P$ is constant. Since $P \propto a^{3/2}$, the
number of stars per interval of semi-major axis is
$\mathrm{d}N/\mathrm{d}a = (\mathrm{d}N/\mathrm{d}P)(\mathrm{d}P/\mathrm{d}a)
\propto a^{1/2}$. A star spends its time at radii of order $a$, so the number
of stars within $r$ grows as $N(<r) \propto r^{3/2}$, and the density is
$\rho \propto r^{-2}\,\mathrm{d}N/\mathrm{d}r \propto r^{-3/2}$. A period
prior $p(P) \propto P^{(3-2\gamma)/3}$ instead corresponds to
$\rho \propto r^{-\gamma}$, and $p(e) \propto e\,(1-e^2)^{-\beta}$ to a
velocity anisotropy $\beta$, the same at every radius. The factor
$(1-e^2)^{-\beta}$ favors eccentric, radial orbits for $\beta > 0$ and
near-circular ones for $\beta < 0$. Because the prior in our fits excludes $e \geq 0.99$,
the anisotropy at the radii of the stars is slightly lower than $\beta$;
Section~\ref{sec:priors} uses these generalizations and quotes these
effective values.

\section{IMBH parameters of all fits}
\label{app:fits}
\setcounter{table}{0}%

Table~\ref{tab:system} lists the IMBH parameters of the baseline fit and of
every variation of Section~\ref{sec:priors}, which Figure~\ref{fig:variants}
compares graphically.

\begin{table*}[!tbp]
  \centering
  \caption{IMBH parameters (median and $68\%$ credible interval) of the
  baseline fit and of the variations of Section~\ref{sec:priors} (Figure~\ref{fig:variants}),
  computed on the grid. Offsets are relative to the
  \citetalias{Anderson2010} center; positive $\Delta\alpha^*_0$ is east. All
  variations use the same likelihood terms and priors as the baseline fit, including
  the accelerations, except where the Variation column states otherwise. The
  fourth column is the one-sided $99\%$ credible lower limit on $M_\bullet$.}
  \label{tab:system}
  \begin{tabular}{llcccc}
    \hline
    Stars & Variation & $M_\bullet$ & $M_\bullet$ (99\% lower) & $\Delta\alpha^*_0$ & $\Delta\delta_0$ \\
          &           & ($10^4\,\Msun$) & ($10^4\,\Msun$) & (mas) & (mas) \\
    \hline
    A, C, D, E, F & \textbf{Baseline} & $\mathbf{4.5^{+1.2}_{-0.7}}$ & $\mathbf{3.2}$ & $\mathbf{+50^{+270}_{-440}}$ & $\mathbf{+440^{+260}_{-360}}$ \\
    \hline
    C, D, E, F & Remove A & $4.0^{+1.4}_{-0.7}$ & $2.8$ & $+350^{+240}_{-250}$ & $+590^{+260}_{-360}$ \\
    A, D, E, F & Remove C & $4.9^{+1.6}_{-0.9}$ & $3.2$ & $+60^{+360}_{-540}$ & $+400^{+340}_{-440}$ \\
    A, C, E, F & Remove D & $5.1^{+1.7}_{-1.0}$ & $3.4$ & $-290^{+430}_{-510}$ & $+400^{+360}_{-430}$ \\
    A, C, D, F & Remove E & $4.6^{+1.4}_{-0.8}$ & $3.2$ & $-60^{+330}_{-470}$ & $+430^{+280}_{-380}$ \\
    A, C, D, E & Remove F & $4.3^{+1.5}_{-0.9}$ & $2.8$ & $-130^{+380}_{-400}$ & $+330^{+330}_{-340}$ \\
    \hline
    A--F & Add B & $4.2^{+1.0}_{-0.6}$ & $3.1$ & $+150^{+240}_{-330}$ & $+390^{+250}_{-340}$ \\
    A, C--G & Add G & $4.6^{+1.1}_{-0.7}$ & $3.3$ & $-20^{+290}_{-430}$ & $+510^{+230}_{-360}$ \\
    A--G & Add B and G & $4.4^{+0.9}_{-0.6}$ & $3.3$ & $+70^{+250}_{-360}$ & $+480^{+220}_{-330}$ \\
    \hline
    A, C, D, E, F & No LOS velocities & $4.7^{+1.4}_{-0.8}$ & $3.3$ & $+100^{+280}_{-440}$ & $+470^{+260}_{-370}$ \\
    A, C, D, E, F & No accelerations & $4.3^{+1.0}_{-0.6}$ & $3.2$ & $-30^{+270}_{-320}$ & $+280^{+330}_{-340}$ \\
    \hline
    A, C, D, E, F & $\rho \propto r^{-1}$ & $4.2^{+1.1}_{-0.6}$ & $3.1$ & $+10^{+270}_{-450}$ & $+390^{+280}_{-370}$ \\
    A, C, D, E, F & $\rho \propto r^{-7/4}$ & $4.7^{+1.4}_{-0.8}$ & $3.3$ & $+70^{+260}_{-440}$ & $+470^{+250}_{-360}$ \\
    A, C, D, E, F & $\beta \approx -0.3$ (tangential) & $4.7^{+1.3}_{-0.8}$ & $3.3$ & $0^{+300}_{-420}$ & $+410^{+280}_{-360}$ \\
    A, C, D, E, F & $\beta \approx +0.3$ (radial) & $4.2^{+1.0}_{-0.6}$ & $3.1$ & $+120^{+200}_{-430}$ & $+490^{+220}_{-340}$ \\
    A, C, D, E, F & $P_\mathrm{max} = 2.5\times10^5$\,yr & $4.5^{+1.3}_{-0.8}$ & $3.2$ & $+60^{+260}_{-440}$ & $+450^{+260}_{-360}$ \\
    A, C, D, E, F & $P_\mathrm{max} = 10^6$\,yr & $4.4^{+1.2}_{-0.7}$ & $3.2$ & $+40^{+270}_{-440}$ & $+440^{+260}_{-360}$ \\
    A, C, D, E, F & Uniform mass prior & $4.7^{+1.4}_{-0.8}$ & $3.2$ & $+40^{+300}_{-480}$ & $+440^{+280}_{-380}$ \\
    \hline
  \end{tabular}
  \tablecomments{The parallax posterior reproduces its prior,
  $\mathcal{N}(0.1842,\, 0.0017)$~mas (Section~\ref{sec:model_priors}), in
  every case and is omitted from the table.}
\end{table*}

\section{Posterior distributions}
\label{app:corner}

\begin{figure*}[!tbp]
  \centering
  \includegraphics[width=\textwidth]{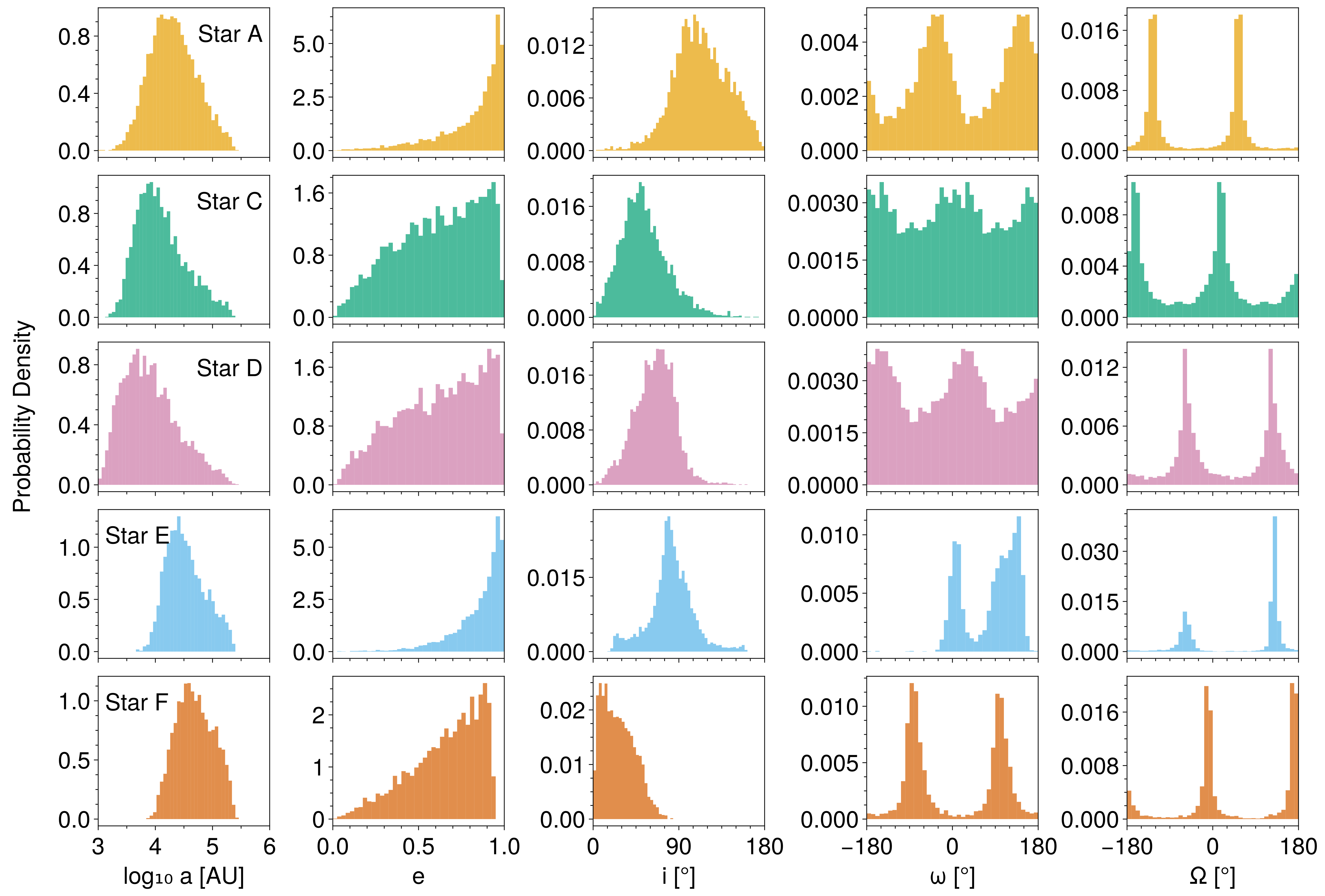}
  \caption{Marginal posterior distributions of orbital elements ($a$,
  $e$, $i$, $\omega$, $\Omega$) for each of the five fast-moving stars, from
  the posterior draws of the baseline fit. For stars A, C, and D, which have no
  measured LOS velocity, the data do not distinguish an orbit from its mirror
  image through the plane of the sky ($z \to -z$,
  $v_\mathrm{LOS} \to -v_\mathrm{LOS}$), which has the same $a$, $e$, and $i$
  but $\Omega$ and $\omega$ shifted by $180\degr$
  (Section~\ref{sec:orbits}); their $\Omega$ and $\omega$ posteriors
  therefore have two peaks $180\degr$ apart. For stars E and F, the sign of
  $z$ is also undetermined (Table~\ref{tab:orbits}).}
  \label{fig:posteriors}
\end{figure*}

Figure~\ref{fig:posteriors} shows the marginal posterior distributions of
the orbital elements of each star, from the posterior draws of the baseline fit.

\bibliography{References}{}
\bibliographystyle{aasjournalv7}

\end{document}